# High-fidelity dynamic tomographic volumetric printing and sacrificial overprinting

Seyyed Kaveh Hedayati[1,4,†], Hossein Safari[2,†,*], Anjana Sri Sai[1], Roozbeh Salajeghe[1], Javier Lopez Navas[1], Jon Spangenberg[1], Jeppe Revall Frisvad[3], Wei Yan[2], Kristoffer Almdal[2], Aminul Islam[1,4,**]

[1] *Department of Civil and Mechanical Engineering, Technical University of Denmark, 2800 Kgs. Lyngby, Denmark.*

[2] *Department of Chemistry, Technical University of Denmark, 2800 Kgs. Lyngby, Denmark.*

[3] *Department of Applied Mathematics and Computer Science, Technical University of Denmark, 2800 Kgs. Lyngby, Denmark.*

[4] *Centre for Acoustic-Mechanical Microsystems (CAMM), Technical University of Denmark, 2800 Kgs. Lyngby, Denmark.*

† Seyyed Kaveh Hedayati and Hossein Safari contributed equally to this work.

To whom correspondence should be addressed (*hossa@dtu.dk **mais@dtu.dk)

# Abstract

Refractive-index (RI) evolution during photopolymerization alters light propagation in tomographic volumetric additive manufacturing (TVAM). Here, a computational framework characterizes this evolving optical response and incorporates it into dynamic projection design. A photopolymerization simulator calibrated against conversion measurements is coupled with wavelength-dependent RI characterization to predict time-resolved three-dimensional RI fields. Simulated shadowgraphs capture the principal experimental features and establish temporal correspondence between simulation and printing. These fields guide nonlinear ray tracing and optimization of angle- and time-dependent projections, yielding free-form structures with mean absolute surface deviations down to 60 µm. The nonlinear ray tracing framework is extended to sacrificial-template volumetric overprinting (SOVAM), which defines fine internal features independently of tomographic dose contrast. Dissolvable templates fabricated by liquid crystal display printing are mechanically aligned by an integrated cap and notch, without engineered support baths or rheology modifiers, while projections account for template-induced refraction. Templates with 150 µm nominal walls yield continuous, curved lattice channels with section-averaged widths of 186–295 µm, three to five times narrower than those produced by direct TVAM on the same platform. Complex cavities, helical channels, imprinted surface textures, and handling of soft prints demonstrate further capabilities. This approach combines rapid volumetric fabrication with the fine internal feature definition of layer-by-layer printing.

# 1 Introduction

Tomographic volumetric additive manufacturing (TVAM) is a recently developed vat photopolymerization method that reverses the principles of computed tomography (CT) to enable rapid, support-free volumetric fabrication of 3D structures with smooth surfaces [1–5]. Instead of sequential fabrication, TVAM computes and projects 2D structured light patterns into a rotating vat of photosensitive resin, where the cumulative superposition of many angular projections generates a 3D dose field that selectively solidifies the target geometry quasi-simultaneously [2,5].

Previous research has established TVAM as a rapid fabrication approach capable of producing complex 3D structures within seconds to minutes [2–6]. Attempts to improve print fidelity and feature resolution have largely progressed along three complementary fronts: improving optical design and dose delivery [5,7], tailoring resin formulation and photochemical response [7,8], and developing more advanced algorithms for light-pattern generation and optimization [2,9–12]. Previous studies have reported positive feature sizes ranging from 20 to 850 µm [1,2,4–6]. In contrast, the resolution of negative features has generally remained lower, with Loterie et al. reporting approximately 500 µm [5]. Although a negative feature size of 31.35 µm has recently been reported in HoloVAM [13], this value appears to represent a best-case, single-feature micro-CT observation, while the broader dataset shows substantial feature-to-feature variability.

The reliable and reproducible production of negative features, such as narrow pores, lattices, and enclosed microchannels, remains a persistent challenge in TVAM. This inherent limitation stems from the fundamental physics of the printing process, in which the superposition of projections deposits an unwanted background dose in areas intended to remain in the uncrosslinked liquid phase. As a result, preserving negative features while surrounding positive features are being solidified becomes increasingly challenging. These effects become more pronounced as feature size decreases, particularly in microfluidic and functional parts, where operational efficacy depends on the precise preservation of negative features. To address this, recent works have explored hybrid process strategies to improve the printability of complex structures in TVAM. For instance, Embedded Extrusion-Volumetric Printing (EmVP) combines nozzle-based extrusion with TVAM to pattern inks and cell-laden materials prior to TVAM [14,15]. This methodology has been expanded by using thermoreversible gelatin matrices and engineered support baths [16,17]. However, those methods were designed to produce multi-material and sacrificial structures; the resolution of the printed parts was limited primarily by the extruded filament diameter, toolpath mechanics, and the need for complex rheological tuning to maintain print fidelity during the TVAM process. These limitations highlight the need for fabrication methods that separate negative-feature formation from extrusion mechanics and complex bath rheology, while retaining the advantages of TVAM.

The evolution of refractive index (RI) during photopolymerization in TVAM, particularly in acrylate-based resins, and its impact on light propagation also remain largely unexplored. Tomographic shadowgraphy and Schlieren imaging techniques have already been used to visualize these RI variations during curing [5,18–20]. Recovering such RI fields from 2D metrology, however, remains highly challenging, as the underlying inverse problem is strongly nonlinear and mathematically ill-posed due to the rapid temporal evolution of RI [5,18]. The current projection-design algorithms are still largely inherited from CT-style reconstruction, such as the Radon transform and its inverse, which implicitly assume linear, time-invariant light transport. Although more recent studies have introduced improved optical models that account for nonidealities such as interfacial reflection and refraction, attenuation, and scattering, these models still neglect the dynamic internal refraction that arises as the resin’s RI evolves during photopolymerization [21,22]. This spatiotemporal evolution of RI creates a model-reality mismatch, as the act of printing itself alters the light transport that ultimately determines the printed shape. Quantifying these transient RI fields is therefore important for improving process predictability and potentially print fidelity in TVAM. Recent works have shown that calibrated multiphysics simulators can successfully predict the spatiotemporal evolution of photopolymerization [20,23] , thereby paving the way for predicting the evolution of the resin’s optical properties. However, these simulators currently face two major limitations. They still rely on CT-based light-transport models that neglect important optical non-idealities, and they remain computationally expensive, often requiring several hours of computation even on high-performance computing clusters [20].

Here, we first introduce a new computational framework for dynamic projection design in TVAM that captures and compensates for nonlinear optical effects that arise during photopolymerization. This framework couples a GPU-accelerated multiphysics simulator, which we refer to as *TVPSim*, with a physically based nonlinear ray tracer and uses kinetic and optical calibrations to predict the spatiotemporal evolution of refractive index during curing. The predictive capability of the framework is validated by a qualitative comparison between time-resolved simulated shadowgraphy images and their experimental counterparts. We next demonstrate the practical applicability of our nonlinear ray tracing framework under challenging optical conditions by introducing a hybrid printing methodology that combines LCD vat photopolymerization with TVAM to improve the fabrication of negative features. This approach synergizes layer-by-layer LCD printing resolution with the fabrication speed characteristic of TVAM. The method starts by 3D-printing sacrificial templates from a commercial water-soluble resin using an LCD printer. These templates are later submerged in photoresin, where TVAM is applied to rapidly overprint the bulk geometry within tens of seconds. After post-processing, the sacrificial templates are selectively dissolved, and a final component that replicates the complex negative microscale features of the original template is formed.

This integrated methodology will address several fundamental challenges in TVAM. First, sacrificial structures can be used as temporary support for soft, early-gel TVAM-printed parts. This technique supports the processing of low-viscosity resins that would otherwise deform easily. Second, the LCD-printed templates enable the deterministic fabrication of complex porous architectures and negative features down to 186 µm, thereby avoiding the over-polymerization issues of standard TVAM. Third, functional surface microtextures can be directly imprinted onto the TVAM using customized LCD-printed parts. Finally, 3D microfluidic channels can be fabricated with resolutions dictated only by the LCD process, while VAM rapidly encloses the bulk geometry.

## 2 Nonlinear Light Propagation

At a fixed projection wavelength, an optically transparent photoresin can be modeled as an isotropic, absorbing dielectric with negligible emission and scattering, while its optical properties evolve spatiotemporally. Although both the projected illumination and the material properties change during printing, the optical transit time across the vat is much shorter than the timescales of these changes. We therefore adopt a quasi-static approximation, neglecting the explicit time-derivative term in the non-stationary radiative transfer equation and solving a stationary light-transport problem for each projected frame. Within each calculation, the incident illumination and the instantaneous optical properties, described by $n(r,t)$ and $\mu_a(r,t)$, are held fixed. For a ray characteristic $r(s;t)$ with unit tangent $\hat{s} = dr/ds$, the stationary, non-scattering refractive radiative transfer equation reduces to [24–26]:

$$n^2(r,t)\frac{d}{ds}[\frac{L(r,\hat{s},t)}{n^2(r,t)}] = -\mu_a(r,t)L(r,\hat{s},t). \tag{1}$$

Here, $L$ is radiance, $s$ is geometric arclength along the curved ray, $t$ denotes process time, and $\mu_a$ is the absorption coefficient. Equation (1) states that the basic radiance, $L/n^2$, is conserved along a lossless refractive characteristic and is attenuated only by absorption. It therefore separates two coupled effects: the refractive-index field determines the trajectory through phase space, whereas absorption accumulates along the actual trajectory.

The straight-ray model commonly used for tomographic projection assumes a spatially uniform refractive index. Under that condition, $\nabla n = 0$, the propagation direction remains constant inside each homogeneous region, and Eq. (1) reduces to Beer-Lambert attenuation along a straight path [21,22,27]. During photopolymerization, however, conversion-induced gradients in $n$ change the mapping between projector pixels and material points. Therefore, the projected rays may follow curved trajectories inside the resin as RI gradients evolve.

For each quasi-static optical state, geometrical optics relates the eikonal function $S(r,t)$ to the refractive-index field through [28,29]:

$$|\nabla S| = n, \qquad \hat{s} = \frac{\nabla S}{n}. \tag{2}$$

Here, $S$ is a solution of the eikonal equation, and its level surfaces represent wavefronts. The corresponding ray characteristic is governed by the arclength-parameterized first-order system [28] :

$$\frac{dr}{ds} = \hat{s}, \qquad \frac{d\hat{s}}{ds} = \frac{\nabla n - \hat{s}(\hat{s} \cdot \nabla n)}{n}. \tag{3}$$

Ray curvature in Eq. (3) depends only on the component of $\nabla n$ transverse to $\hat{s}$. Equations (2) and (3) describe continuous refraction within a graded-index resin without introducing artificial interfaces between neighboring voxels or conversion levels. At genuine discontinuities, such as the resin-container or solid-resin boundaries, the continuous ray equation is supplemented by Snell refraction and Fresnel transmission.

Integrating Eq. (1) along a characteristic gives

$$L(s,t) = L(0,t) \left[\frac{n(r(s;t),t)}{n(r(0;t),t)}\right]^2 exp\left[-\int_0^s \mu_a\,(r(\xi;t),t)\,d\xi\right]. \tag{4}$$

Within a region with continuous RI variations, Eq. (4) describes how the radiance carried by a single curved ray changes because of spatiotemporal RI variations as well as optical absorption. If the ray crosses a discrete dielectric interface, its radiance is additionally multiplied by the corresponding transmission coefficient. Spatial variations in refractive index can cause neighboring rays to converge or diverge, redistributing the optical power and producing focused and underexposed regions whose positions and strengths change as the RI field evolves.

# 3 Results and Discussion

## 3.1 Calibrated Refractive-Index Fields Enable Dynamic Projection Design

TVAM is an intrinsically dynamic process in which angularly structured illumination drives photopolymerization and progressively changes the resin's chemical, physical, and optical state. Recent work has highlighted the need to incorporate these evolving optical properties into TVAM light-transport models [20,30]. To account for these effects, we coupled calibrated photopolymerization kinetics with measured conversion-dependent RI and time-resolved shadowgraphy, reconstructing an optical history from which projections could be optimized over the complete exposure (Figure 1). We used an index-matching bath to reduce refraction at the vial interfaces, allowing collimated red illumination along the perpendicular imaging axis to resolve contrast within the curing resin (Figure 1a). To validate our framework across geometries with complex surfaces, fine features, and internal voids, we printed five representative models: David, Thinker, an ear, a gyroid, and Francis, whose CAD geometries are shown in the first column of Figure 2a–e, respectively. For each geometry, we initially optimized a set of static patterns for homogeneous resin under ideal index matching and projected this angular sequence on each rotation, while recording the developing shadowgraph contrast.

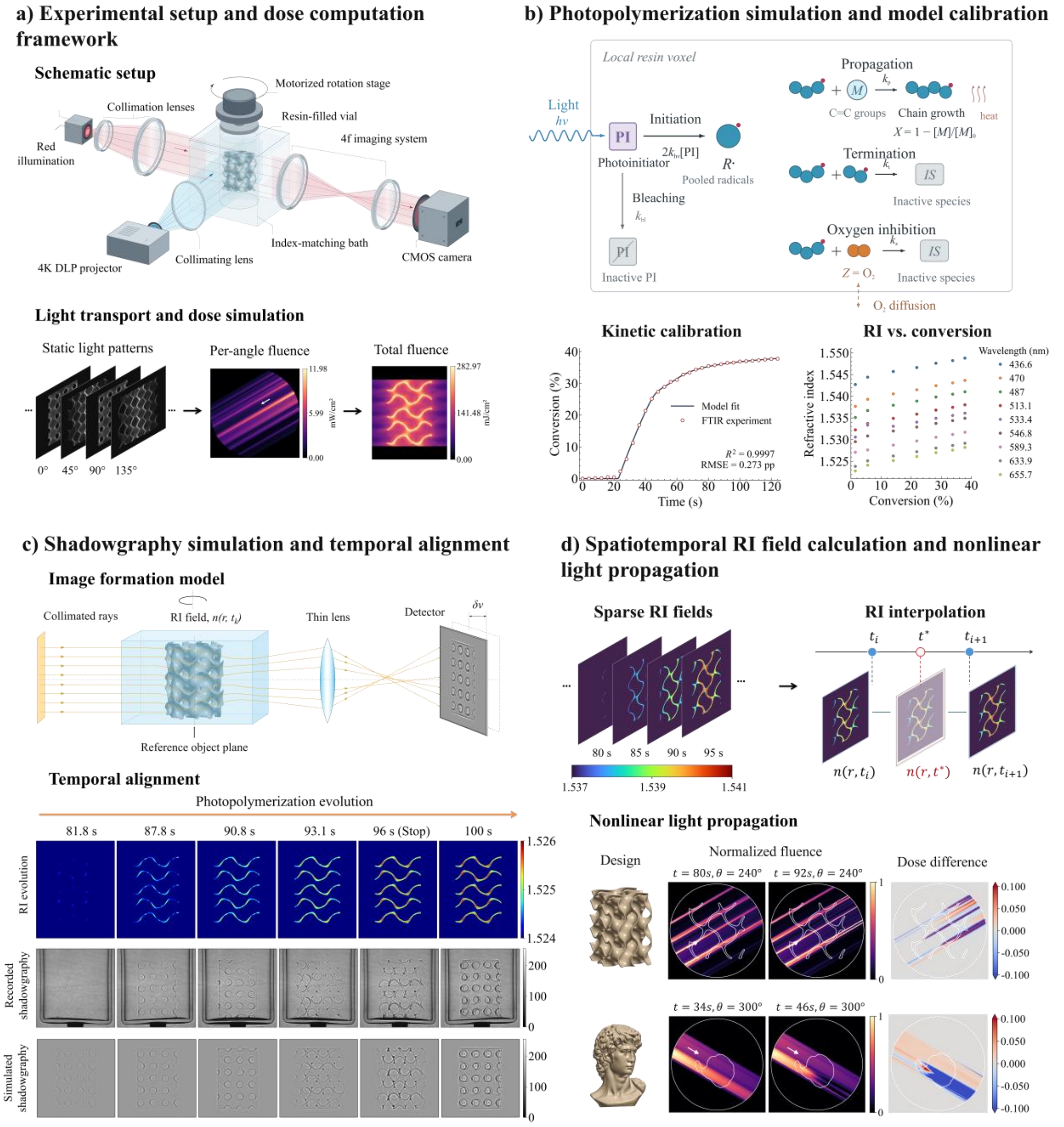

**Figure 1.** Experimental and computational framework for spatiotemporal refractive-index characterization and nonlinear light propagation in TVAM. a) Experimental setup, static light-pattern generation, and computation of the resulting light-dose distribution. b) Photopolymerization reaction model, kinetic calibration against ATR-FTIR measurements of double-bond conversion, and characterization of the wavelength-dependent RI as a function of conversion. c) Shadowgraphy image formation model and temporal alignment of simulated RI evolution through comparison of experimental and simulated shadowgraphy sequences. The caustics in shadowgraphs do not directly correspond to the actual gel boundary. d) Generation of temporally sparse 3D RI fields and interpolation at intermediate projection times. Nonlinear light-propagation simulations are presented for two representative geometries at different times but identical projection angles, showing the corresponding fluence distributions and dose differences. The authors used GPT-6.2 Astra (OpenAI) to improve the visual clarity of the schematics in panels (a) and (c).

We first investigated whether the evolving RI fields could be recovered directly from shadowgraphy recordings (Supplementary Note 5, Supporting Information). Figure S5 shows the reconstruction results for the gyroid geometry. The direct reconstruction used angle-matched frames from the first vial rotation as background references, assuming that the background at a given vial angle remained unchanged during printing. Although the inverse model recovered representative RI distributions and qualitatively reproduced the developing shadowgraph contrast (Figure S5d,f), substantial structured residuals remained between the predicted and measured images (Figure S5e). These discrepancies may reflect limitations of the image-formation model in reproducing the actual experimental caustics, along with temporal changes in the optical background not captured by the initial reference frames. Intensity changes beyond the principal gyroid features in the background-referenced images further suggest a contribution from background evolution (Figure S5c), which could be incorrectly attributed to RI variations during reconstruction. These unresolved contributions limited confidence in using the reconstructed fields directly for projection optimization. We therefore used our calibrated photopolymerization simulator to recover these maps.

For the initial photopolymerization simulations, we combined the measured projector response with straight-ray light propagation to calculate the three-dimensional fluence-rate distribution for each static projection pattern (Figure 1a,b and Figure S7b, Supporting Information). The photopolymerization model was first calibrated against attenuated total reflectance Fourier transform infrared spectroscopy (ATR-FTIR) measurements of double-bond conversion. The fitted model successfully captured the measured kinetics and reproduced the oxygen inhibition period, rapid rise in conversion, and subsequent plateau (Figure 1b; Supplementary Note 2 and Table S1, Supporting Information). Using these calibrated kinetics and the calculated fluence-rate fields, *TVPSim* predicted the spatiotemporal evolution of conversion for each geometry (Supplementary Note 1, Supporting Information).

Mapping these conversion fields to RI at the 630 nm imaging wavelength using the measured conversion–RI relationship allowed us to compute the corresponding shadowgraphs and compare simulation and experiment through the same optical observable (Figure 1b; Figure S4, Supplementary Note 4, Supporting Information). To account for transmission losses neglected by the idealized projection model, we introduced a spatially uniform scaling factor for the incident irradiance. We adjusted this factor by recomputing photopolymerization and comparing simulated and recorded shadowgraphs at selected experimental times, with the fitted kinetic parameters held fixed. This calibration brought the simulated optical evolution onto the experimental exposure timeline. Figure S4b compares the experimental gyroid shadowgraphs with those simulated using the resulting RI history. Although the simulations captured the emergence and growth of the principal bright and dark features, noticeable discrepancies remained in the extent of polymerization and the associated caustic patterns, particularly at 93.1 and 96 s. Full simulation results based on the static light patterns are illustrated in Figure S2 for the gyroid structure (Supplementary Information).

To address these discrepancies and improve the agreement with experimental observations, we used the temporally aligned conversion history to calculate an initial RI history at the 460 nm projection wavelength for dynamic projection optimization (Figure 1d and Supplementary Note 3, Supporting Information). Using this RI history, we optimized the projection patterns over the full exposure, employing straight-ray propagation before polymerization onset and nonlinear ray tracing thereafter (Tables S3 and S4, Supporting Information). Therefore, each pattern depended on both projection angle and exposure time, allowing the same angular view to change across successive rotations as the resin's optical properties evolved. To account for these dynamic projections' influence on photopolymerization, we recalculated the three-dimensional fluence-rate distribution for each frame by tracing the optimized patterns through the RI field corresponding to their delivery time. These updated illumination fields captured the local redistribution of light caused by dynamic internal refraction and were subsequently used in a second *TVPSim* simulation, with the irradiance scaling factor reapplied to maintain temporal alignment with the experimental observations. The resulting conversion fields provided a refined RI history, which was then used to generate the final dynamic projections.

Figure 1c compares the experimental gyroid shadowgraphs with those simulated using the refined RI history at 630 nm, while Figure S4 (Supporting Information) directly compares the initial and refined predictions with the same experimental frames. The refined simulations recovered several features that were absent or poorly resolved in the initial predictions, with the simulated caustics more closely matching the experimental contours, particularly along the gyroid boundary at 90.8 s and in the curved regions between neighboring openings at 93.1 and 96 s. The dynamic simulations also reproduced localized streak-like features observed experimentally, although their positions did not fully coincide. Despite these improvements, differences remained in the position, sharpness, and relative contrast of individual caustics. These may reflect discrepancies between the predicted and actual RI fields, as well as the simplified image-formation model, which assumes uniform illumination. Figure S3 (Supporting Information) shows the full simulated dynamic curing sequence for the gyroid, including continued polymerization after illumination ceased at 96 s.

Across the geometries studied, the predicted RI at the projection wavelength varied from approximately 1.5377 to 1.541. Despite this narrow range, spatial gradients in RI produced pronounced local lensing and shadowing effects in the dose distribution. For both the gyroid and David geometries, fluence distributions calculated at the same angle one full rotation apart showed significant local convergence and divergence of the projected light as the RI fields evolved (Figure 1d). By accounting for dose redistribution, the dynamic projection design incorporated the changing correspondence between each projector pixel and the illuminated regions within the photoresin.

## 3.2 Direct TVAM Reproduces Free-Form Solids but Not Narrow Internal Voids

Using the dynamic projections from Section 3.1, we printed five geometries, including the gyroid and David from Figure 1, by direct TVAM on the index-matched 4K platform in 36–96 s each (Table S9, Supporting Information) and compared them with their CAD models by µCT (Figure 2). After point-pair and iterative closest point (ICP) registration, we computed the signed cloud-to-mesh distance over the whole surface, with positive values indicating printed material outside the CAD surface. The David specimen gave the narrowest distribution, with a mean signed deviation of −30.8 µm and a standard deviation of 73.1 µm. The standard deviation corresponds to about five projected pixels. The Thinker had a mean signed deviation closer to zero (+8.3 µm), with a larger standard deviation (154.6 µm). Its deviation map shows locally undersized features in the upper region. The Francis specimen was shifted to positive values (+59.2 µm, standard deviation 144.2 µm). Polymerization extended slightly beyond the intended boundary in some regions. For comparison, mean absolute surface deviations of 200–280 µm have been reported for hybrid volumetric prints in GelMA hydrogels [31] and of 230 µm in acrylate resins [32], whereas the mean absolute deviation here was 60 ± 51 µm for the David specimen.

Two geometries deviated more. Among the five geometries, the ear showed the largest negative deviation (−469.6 µm) and the widest standard deviation (428.2 µm). The printed specimen retained the overall ear shape, although some anatomical details were less distinct than in the CAD model (Figure 2c). Insufficient exposure may have left parts of the ear undercured, contributing to the observed undersizing and loss of detail. Thin regions that are only partly converted are also soft and may have deformed during washing, which would add to the loss of detail seen here. The gyroid had a mean deviation of +113.6 µm and a standard deviation of 176.5 µm. The positive mean shows excess material at the walls that bound the openings. That is where dose accumulated outside the target matters most, and the gyroid is the first geometry in Figure 2 in which the limits of direct TVAM for internal voids become visible.

The gyroid result reflects a general limitation of volumetric printing, in which negative features are harder to form than positive ones [34]. During exposure, the region intended to become a void is still liquid resin and receives part of the background dose. Orth et al. [33] showed that chemical diffusion and optical blur contributed to undercuring of features approximately 500 µm or smaller under their printing conditions. Underexposure therefore widens a channel, whereas overexposure narrows it and eventually closes it, so narrow channels clog when the dose is raised to complete the rest of the part [34]. Any void that does form must then be emptied of uncured resin through its own openings, which is not possible for a closed cavity. As a result, the smallest voids reported for direct TVAM depend strongly on the system, from about 500 µm in centimeter-scale parts [32,34] to 150 µm in sintered silica glass printed with microscale computed axial lithography [35]. Although accounting for polymerization-induced RI variations and nonlinear light propagation can improve the spatial accuracy of light delivery, it does not overcome the limited dose contrast between intended solid and void regions in TVAM. These constraints motivate an alternative fabrication strategy in which the desired void is defined indirectly through a printable solid geometry, rather than being formed directly as an unpolymerized region. This approach is investigated in the following sections.

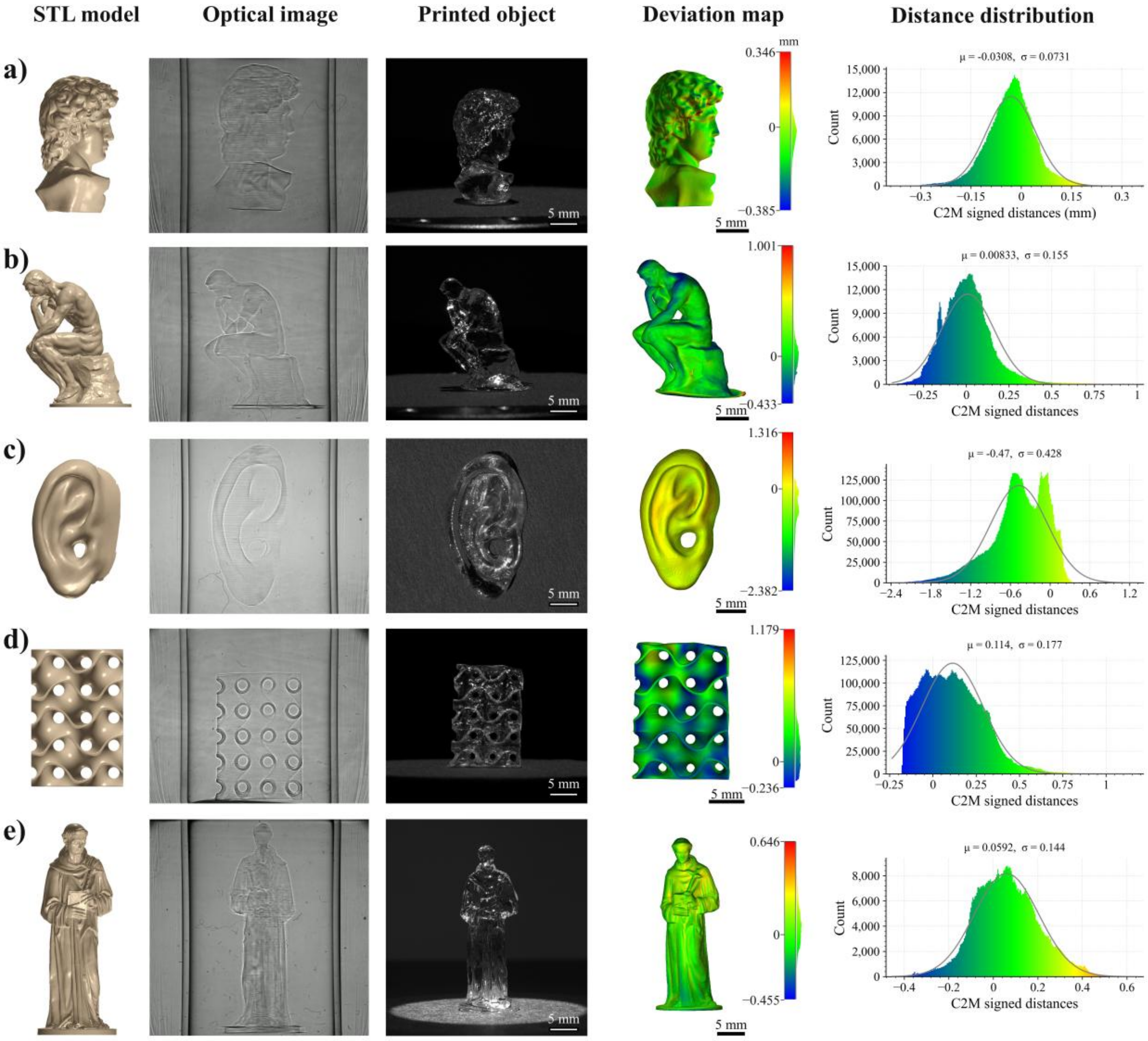

**Figure 2.** Direct TVAM printing with an index-matching bath and μCT-based comparison with the CAD geometry. a) David, b) Thinker, c) ear, d) gyroid, and e) Francis. Columns, from left to right: STL model, in situ shadowgraphy image recorded during printing, photograph of the printed part, μCT surface colored by the signed cloud-to-mesh (C2M) distance to the CAD model, and histogram of the C2M distances with a Gaussian fit (gray line), with the mean ($\mu$) and standard deviation ($\sigma$) of the fit given in mm. Scale bars, 5 mm.

## 3.3 SOVAM Forms Sheet-Like Lattice Voids beyond the Reach of Direct TVAM

Sacrificial-template volumetric overprinting (SOVAM) replaces the liquid resin in the intended negative features with a solid part. An LCD-printed template with a 15 μm layer thickness is suspended in the resin from the vial neck by its cap, overprinted by TVAM, and dissolved in 5 wt% NaOH at 60 °C after the matrix has been post-cured (Figure 3a,b). Overprinting around a solid object has been possible since the first demonstrations of TVAM [36] and has since been extended to more demanding inserts [37,38]. In SOVAM, the insert defines the negative structure and is then removed.

A major practical challenge in volumetric overprinting is maintaining the position of a solid insert within the liquid resin before the surrounding matrix gels [38]. Darkes-Burkey et al. held an endoskeleton from above with a separate printed aligner while the vial was filled and then relied on the gelled resin to hold it [38]. Here, the supporting structure was integrated into the template itself: the cap centers the template along the rotation axis, while an orientation notch establishes its angular position relative to the first projection. The cured template had a refractive index of 1.60 at 589 nm, measured using an Abbe refractometer, resulting in a substantially larger optical mismatch with the surrounding resin than the polymerization-induced RI variations discussed in Section 3.1. Accordingly, projection patterns were calculated using our nonlinear ray-tracing framework, accounting for refraction introduced by the solid template while neglecting the evolving RI variations within the surrounding TVAM resin (Figure 4, third column). This simplification was motivated by the dominant optical effects of the template and practical limitations of the experimental platforms. The index-matched 4K platform also required longer LCD-printed templates, increasing fabrication times and making the structures more susceptible to distortion and difficult to maintain rigid. Meanwhile, the absence of an index-matching bath on the 1080p overprinting platform made polymerization onset difficult to identify from dark-field scattering images, as appreciable contrast emerged only after substantial optical changes had developed. These limitations prevented reliable temporal alignment between simulation and experiment, which was required to incorporate polymerization-induced RI evolution into dynamic projection optimization.

The dissolution step set the choice of resin. Initial overprinting used the high-viscosity (HV) formulation (about 1.2 Pa s; Figure 3e). During template removal, the template swelled from the exposed ends inward before dissolving, and the cured HV matrix also absorbed water and expanded. Channels left by sacrificial columns were therefore wider at the ends (3.6 mm) than at mid-height (2.9 mm), against a nominal diameter of 1.5 mm (Figure S11, Supporting

Information). All further overprinting used the low-viscosity (LV) formulation, which remained visibly intact under the same conditions. With a viscosity of about 0.19 Pa s, the LV resin is far less viscous than the HV resin, and a part forming freely in it could sink. In SOVAM, no rheology modifier was added, because the forming matrix encloses a template that hangs from the vial neck. At the photoinitiator concentration used for printing, the resin had an absorbance of 0.33 at 460 nm over a 10 mm path (Figure 3f), corresponding to about 47% transmission.

Overprinting was performed on a second platform with a 1080p projector and no index-matching bath. Direct TVAM on this platform showed the same limits as in Figure 2. A stepped pyramid was undersized at all six levels (Figure S9, Supporting Information). Relative to the nominal diameters of 5, 7, 9, 11, 13, and 15 mm, the reductions were 4.88%, 3.52%, 1.94%, 1.31%, 1.67%, and 2.65%, corresponding to radius reductions of 72–199 µm and a mean reduction of 2.66%. Uniform shrinkage would give the same relative reduction at every level. Instead, the relative reduction fell from 4.9% at the smallest step to 1.3% at 11 mm and rose again to 2.7% at the largest, pointing to a dimensional change that depends on local dose. In a negative-feature benchmark using our resin composition and printing parameters, the smallest hole that remained open was 0.73 mm for TVAM on this platform, compared with 0.49 mm for the LCD printer used to make the templates (Figure S8, Supporting Information).

For the comparison between direct TVAM and SOVAM, we used a cylindrical Schwarz lattice designed to form thin, curved channels within a solid matrix (Figures 3b–d and S10b). The exposure window was so narrow that a 1% increase in intensity clogged the void. At the exposure that kept it open, channels with a nominal width of 150 µm printed as approximately 1 mm in the center of the cylinder, while over-polymerization advanced from the outer shell toward the center and narrowed the outer channels (Figure 3d). The two regions therefore needed opposite corrections. Keeping the outer channels open required lower intensity, whereas bringing the central channels closer to the target width required higher intensity or longer exposure, which would over-polymerize the outer shell even further [33]. No single exposure could therefore give the designed channel width across the whole lattice. Residual resin also collected in the channels during drying and polymerized during post-curing, which is why such channels are usually flushed with solvent and compressed air before post-curing [32].

With templates of nominal wall thicknesses of 150 and 250 µm, the same architecture gave continuous, curved, sheet-shaped channels throughout the matrix (Figure 3c). Measurements on five µCT sections of each design gave mean channel widths of 186–295 µm for the 150 µm template and 333–437 µm for the 250 µm template, with standard deviations of 20–38 and 39–46 µm. The channels were wider than the nominal template walls in every section. Optical measurements on fractured LCD-printed templates gave wall thicknesses of 161 ± 15 µm and 270 ± 5 µm for the 150 and 250 µm designs (Figure S14, Supporting Information), about 7–8% above nominal. The templates were therefore already slightly oversized before overprinting, by a similar fraction as the sacrificial columns (6–13%; Figure 4c), but this accounts for only a small part of the channel widening measured by µCT. The remainder may reflect the oblique intersection of the curved channel with the section plane and the voxel size. Since each template can be measured before overprinting, a defective template can be rejected before any resin or printing time is used. Compared with the central channels printed by direct TVAM on the same platform (about 1 mm), the 150 µm template gave channels three to five times narrower. It also removed the dependence on a 1% exposure margin, because the void boundary is set by a solid surface rather than by dose contrast.

Two further template effects explain this result. First, the channel stays filled with a solid during washing, drying, and post-curing, so no uncured resin can collect inside it and harden. Second, the volumetric printer no longer sets the void size. The 150 µm template walls span only five pixels of the 1080p projector, and the lattice was formed without an index-matching bath, whereas the finest voids in direct TVAM have mostly required microscale optics and small build volumes [35]. The fine detail here comes from the $16.8 \times 24.8$ µm pixel of the LCD printer, and the lower bound on the void size is set by the LCD printer and by the removal step, both of which can be improved without changing the TVAM process. Since the void is printed as a positive feature of the template, it is not limited by the 0.49 mm negative-feature limit of the LCD printer (Figure S8, Supporting Information). The geometry of the void is also new. Triply periodic lattices printed directly by volumetric methods have thin solid walls separating open pores [33]. The inverse, a thin curved void that branches in three dimensions through a solid, has to our knowledge not been shown by direct TVAM, and it cannot be formed by extruding a filament into a support bath, which is how sacrificial channels have so far been produced in volumetric printing [32,39].

## 3.4 Solid Templates Define Free-Form Cavities and Channels and Support Soft Parts

The same principle extends beyond lattices, as the sacrificial template and surrounding matrix can be designed independently to produce complex internal cavities within arbitrary external geometries. A brain-shaped template embedded within a David head produced an internal cavity connected to the exterior through the channel formed by the template stem, while preserving the external David geometry (Figure 4a). However, this design also revealed limitations associated with template removal. Several David specimens fractured during dissolution, likely due to mechanical stresses induced by swelling of the enclosed template against the surrounding thin-walled structure. Introducing a second opening at the top of the head improved solvent accessibility, while no fractures were observed in the Schwarz lattice specimens with two openings or in the other designs. Beyond these mechanical challenges, the complex surface geometry of the brain-shaped template, combined with its substantial RI mismatch with the surrounding resin, introduced pronounced optical distortions during overprinting. As illustrated in Figure 4a, refraction at the curved template interfaces caused localized focusing and shadowing, producing regions of enhanced and reduced light dose delivery within the surrounding resin. Although projection optimization cannot eliminate these physical effects, accounting for them during pattern generation can partially compensate for the resulting dose redistribution, improving the printability of the intended TVAM structure. Figure S16 (Supporting Information) further demonstrates the importance of accounting for template-induced refraction, where neglecting this effect in the projection calculations resulted in a distorted David outline and substantial loss of surface detail.

Helical templates with a nominal diameter of 1.0 mm, carried on straight supports 0.5 mm in diameter, produced enclosed three-dimensional channels (Figure 4b). Both the helix and the supports dissolved completely, and µCT sections gave local channel diameters of 0.95 and 0.50 mm. Helical channels of similar size have been printed directly around inserts [37], and smaller ones (228 µm in diameter) by extruding a sacrificial ink [32]. The difference is that the channel follows a printed solid, so its size and path are fixed before the resin is added and cannot shift during transfer or vial rotation. Sacrificial columns with nominal diameters of 0.5, 0.75, 1.0, and 1.5 mm gave channels of $0.53 \pm 0.01$, $0.85 \pm 0.01$, $1.08 \pm 0.01$, and $1.65 \pm 0.02$ mm, measured optically (Figure 4c; $n = 5$ measurements per channel). These channels were 6–13% larger than nominal, similar to the 7–8% oversizing of the LCD-printed templates (Section 2.3).

The template is also useful when it is not dissolved. With the extra-low-viscosity (ELV) formulation, which has a viscosity of 0.013 Pa s at 100 $s^{-1}$ (Figure 3e), a part printed around a single 1.5 mm column stayed attached to it through IPA washing and drying. The same part printed without a column was too soft to keep its shape after removal from the vial (Figure S12, Supporting Information).

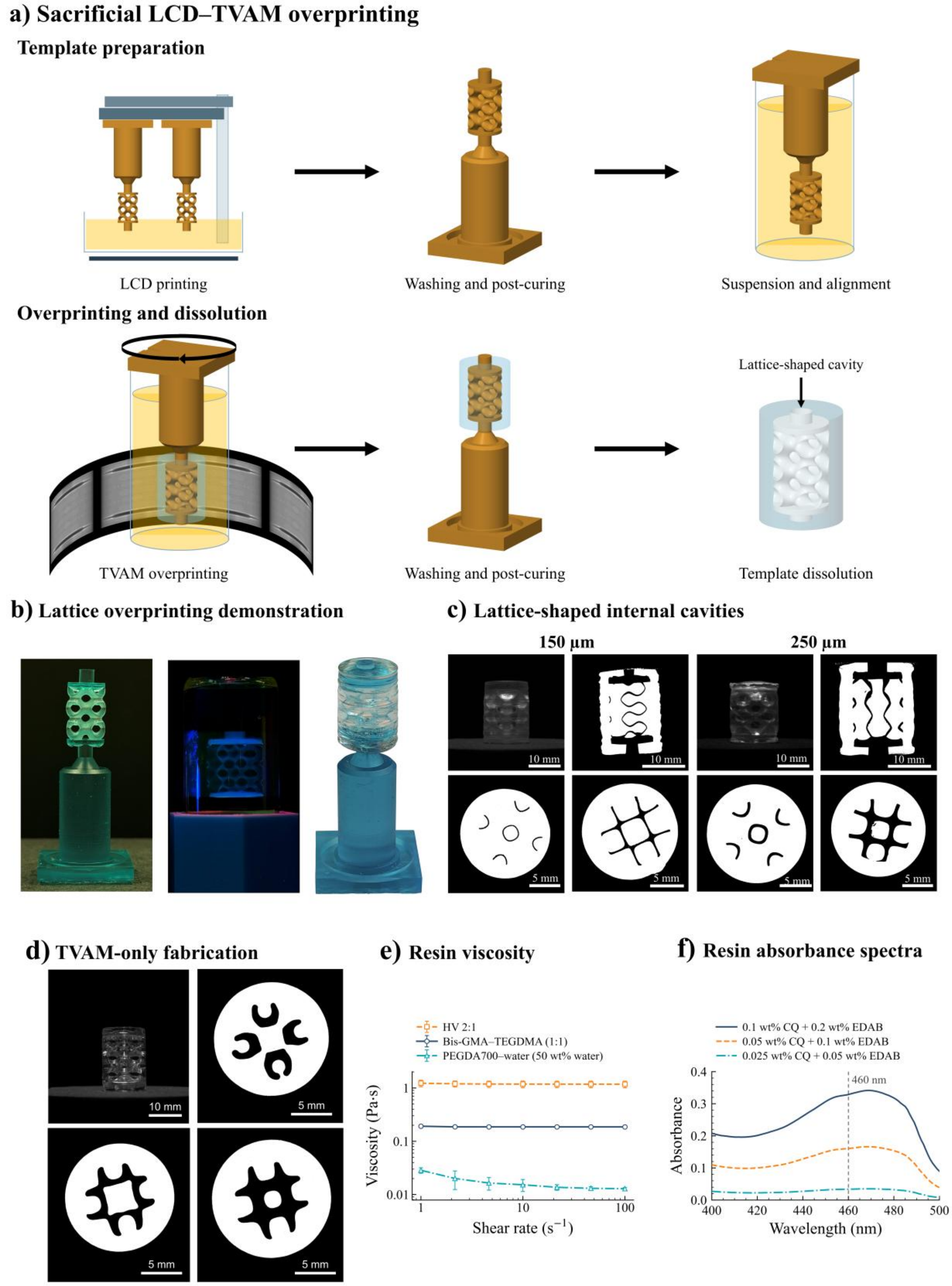

**Figure 3.** Sacrificial-template volumetric overprinting (SOVAM) of lattice-shaped internal cavities. a) Process workflow, from LCD printing of the sacrificial template to TVAM overprinting and template dissolution. b) Cylindrical Schwarz lattice template after LCD printing, during overprinting, and before dissolution. c) Parts overprinted on templates with 150 and 250 μm walls and d) the same Schwarz lattice printed by TVAM alone, shown as photographs and segmented μCT sections. e) Viscosity of the HV, LV, and ELV resins at 25 °C (mean ± SD, $n = 3$). f) UV–Vis absorbance spectra at three CQ/EDAB concentrations. The authors used GPT-6.2 Astra (OpenAI) to improve the clarity of the schematic in panel (a).

Soft volumetric prints are difficult to recover without damage [40], and a matrix this soft would also be difficult to build layer by layer, because of the forces applied to incomplete structures during the build [36]. In SOVAM, it forms in a single exposure around a rigid template that carries it through post-processing. A retained template can also form a positive feature of a second, rigid material inside the TVAM matrix (Figure S13, Supporting Information). On the imprinted TVAM surface, the pooled mean width was 250 µm for nominally 250 µm features and 490.3 µm for nominally 500 µm gaps, while nominally 200 µm ribs and channels measured 190 ± 7 µm and 219 ± 15 µm, respectively (Figure S15, Supporting Information). Such line patterns can be used to modify surface wettability [41]

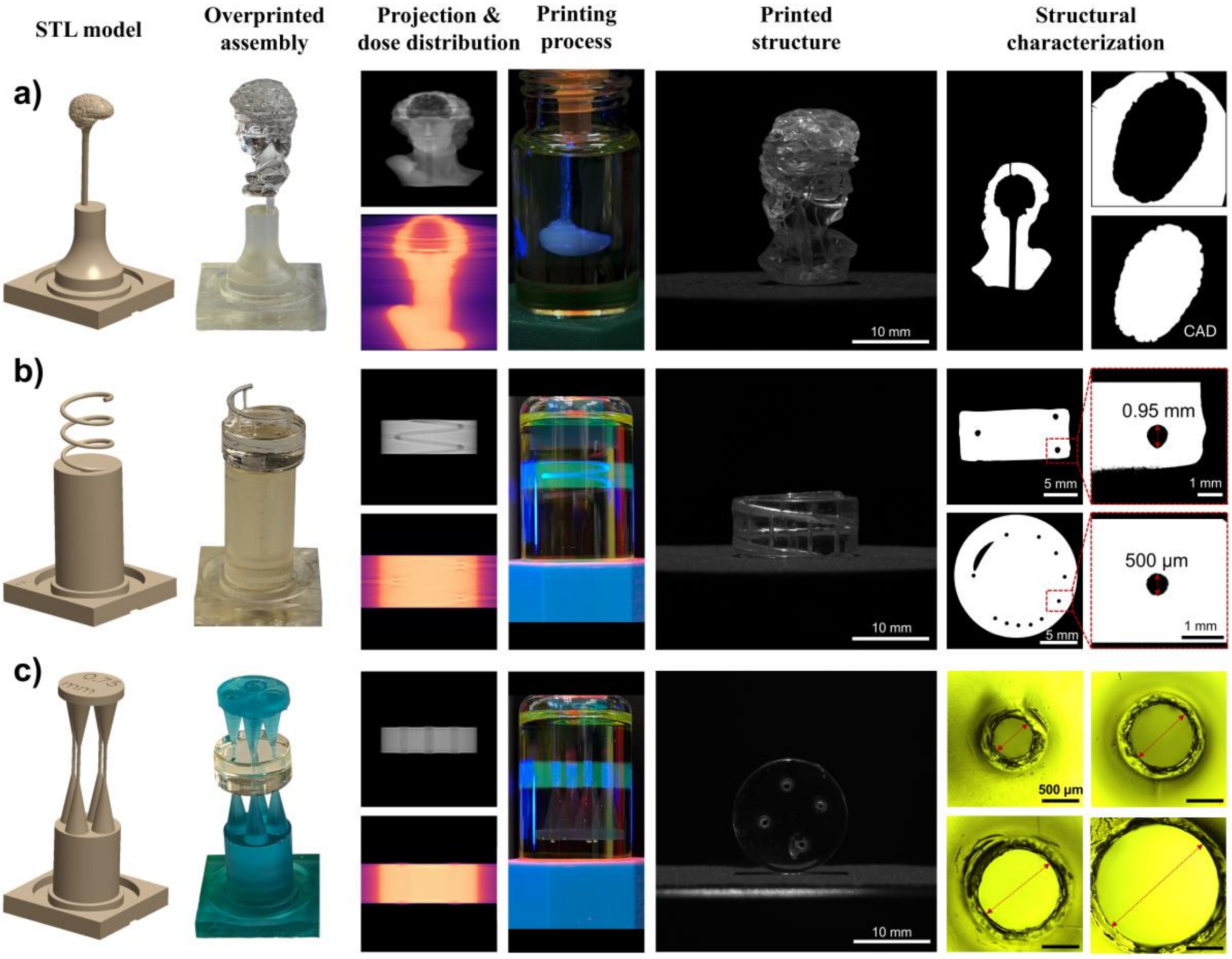

**Figure 4.** Template-defined internal features produced by SOVAM: a) brain-shaped cavity inside a David head, b) helical channels, and c) hollow pillars. Columns, left to right: template STL model, overprinted assembly, projection (top) and computed dose distribution (bottom), overprinting in progress, printed part after template dissolution, and structural characterization by segmented µCT sections compared with the CAD cross-section (a), µCT sections of the channels (b), and transmitted-light micrographs (c).

### 3.5 Solid Templates Avoid Engineered Baths and Simplify Alignment, Handling, and Scale-Up

Figures 3 and 4 show a single template defining Schwarz lattice voids, cavities, channels, and surface patterns, and carrying soft parts. Table S13 (Supporting Information) compares SOVAM with other routes to internal features in volumetric printing. In embedded extrusion–volumetric printing, the second material or the sacrificial phase is extruded into a bath whose rheology must hold it in place until exposure [31,32,39], and two-material parts additionally require matched gelation times and refractive indices [32]. The extruded feature is still liquid when it is cured and is held only by the bath. Oozing during nozzle travel and damage to some bath formulations from the moving nozzle have been reported [31,32], and the vial must be transferred between printers without disturbing the deposit [32].

In SOVAM, the internal feature is solid. The LCD printer produces several templates in one run from a commercial dissolvable resin, and TVAM forms the bulk in 24–48 s, without layer lines on the outer surface, in a resin that needs no chemical modification. The template maintains its shape during handling, vial rotation, and exposure, and the cap and notch mechanically fix its position and angle.

The cap also addresses a problem that grows with print size since TVAM parts are still removed by hand. At larger build volumes, the low photoinitiator concentration required for light penetration yields soft green parts that can be easily deformed during extraction and washing steps [40]. The template cap provides a rigid, predefined handling point, so the part can be extracted and post-processed without contact with the green matrix, a step towards automated TVAM that remains to be demonstrated at scale.

SOVAM requires additional steps for template fabrication and dissolution, which make it slower than direct TVAM. The removal step also limits the matrix to materials that tolerate hot alkaline solution, and every void needs at least one opening, preferably two.

# 4 Conclusion

We developed a calibrated workflow that predicts the evolving optical state of a curing resin and incorporates it into TVAM projection design. Combining photopolymerization kinetics with measured conversion-dependent RI enabled time-resolved shadowgraphy simulations that agreed closely with experiment and established temporal correspondence between the predicted and observed optical evolution. The resulting RI histories informed nonlinear ray tracing and dynamic projection optimization over the complete exposure. µCT characterization of the fabricated free-form structures showed mean absolute surface deviations down to 60 µm.

Under the conditions investigated, the predicted RI changes were most pronounced toward the end of the exposure. Repeating the photopolymerization simulation using the optimized dynamic projection patterns refined the predicted RI evolution, bringing the simulated caustic patterns into closer qualitative agreement with the experimental shadowgraphs. The evolving RI gradients redistributed the delivered light dose through local focusing and shadowing, with the magnitude and spatial distribution of these effects depending on the geometry. Therefore, it remains difficult to distinguish the relative contributions of straight-ray optimization and nonlinear light propagation modeling to the observed improvements in print quality across different geometries. Although dynamic projection optimization compensated for local over- and underexposure near feature boundaries, refraction-induced streak artifacts persisted in the fabricated parts, indicating that accounting for internal refraction during projection design does not necessarily eliminate artifacts arising from the underlying lensing effects. Furthermore, incorporating nonlinear light propagation into the current projection design framework requires at least an additional sacrificial print and multiple simulations to predict the evolving RI field and align it temporally with the experiments. Future work could integrate the presented nonlinear ray tracing with simulated RI fields as prior information, along with a calibrated camera model, to improve direct spatiotemporal RI reconstruction from experimental shadowgraphs.

Sacrificial-template volumetric overprinting (SOVAM) extended the nonlinear ray tracing approach to fabrication around prefabricated internal geometries. Accounting for template-induced refraction preserved the intended external form despite substantial RI mismatch. Selective dissolution produced continuous, curved lattice channels with section-averaged widths of 186–295 µm from templates with 150 µm nominal walls, together with complex cavities and enclosed three-dimensional channels. Imprinted surface textures, support-assisted handling of soft prints, and retained positive features demonstrated further applications of the workflow. The internal architecture could therefore be defined independently of the volumetric exposure used to form the surrounding matrix.

Further development of SOVAM can focus on template precision and the optical and chemical compatibility of the template–matrix pair. Swelling during dissolution altered dimensions and likely contributed to fracture in some enclosed specimens, while strong template-induced refraction produced lensing and shadowing that projection optimization could only partly compensate. Higher-resolution templates, sacrificial materials with reduced swelling and smaller RI mismatch, and gentler removal chemistries offer routes to refine dimensional transfer and broaden material compatibility. Incorporating solvent-access pathways during part design could facilitate removal from complex cavities. Batch template fabrication and parallel dissolution could improve throughput, while the integrated cap provides a defined interface for automated extraction and post-processing of larger prints. These directions could extend the demonstrated combination of rapid volumetric fabrication and independently defined internal features toward finer architectures and more automated manufacturing.

# 5 Experimental Section

***Materials:*** Poly(ethylene glycol) diacrylate (PEGDA; $M_n$ of 250 and 700 g $mol^{-1}$), bisphenol A glycerolate diacrylate (BPAGDA), triethylene glycol dimethacrylate (TEGDMA), bisphenol A glycerolate dimethacrylate (Bis-GMA), camphorquinone (CQ), and ethyl 4-(dimethylamino)benzoate (EDAB) were purchased from Sigma-Aldrich and used as received. Two commercial water-soluble resins, IM 2.0 Special 1 and General Purpose 2 (AddiFab, Denmark), were used to print the sacrificial templates. 2-Propanol (IPA) and sodium hydroxide (NaOH) were purchased from VWR (BDH Chemicals). Deionized (DI) water was used to prepare the ELV formulation and the NaOH solution and to rinse printed parts after template dissolution.

***Photoresin preparation:*** Three photoresins were prepared. The HV formulation contained PEGDA (Mn = 250 g $mol^{-1}$) and BPAGDA at a 1:2 mass ratio, and the LV formulation contained TEGDMA and Bis-GMA at a 1:1 mass ratio. The ELV formulation combined PEGDA (Mn = 700 g $mol^{-1}$) and DI water at a 1:1 mass ratio. CQ and EDAB were added to each formulation at 0.10 and 0.20 wt%, respectively, relative to the final formulation mass (Table S12, Supporting Information). All formulations were mixed in amber borosilicate glass bottles (DURAN) at 50 °C for 1 h on a heated resin mixer (Xiamen Goofoo Technology Co., Ltd., China); the ELV formulation was additionally ultrasonicated for 10 min. The resins were stored at room temperature protected from light. Before printing, each resin was heated to 50 °C, transferred into the printing vials, and degassed under vacuum. The filled vials were then wrapped in aluminum foil and kept in the dark at room temperature for 24 h so that the dissolved-oxygen concentration could equilibrate throughout the resin volume, which reduces spatial variation in oxygen inhibition.

***Rheological characterization:*** The steady-shear viscosities of the HV, LV, and ELV photoresins were measured at 25 °C on a Discovery HR-2 hybrid rheometer (TA Instruments) fitted with a 40 mm stainless-steel parallel-plate geometry and a Peltier-controlled lower plate. The gap was set to 500 µm. Each loaded sample was presheared at 5 $s^{-1}$ for 20 s and then left to equilibrate for 30 s. Viscosity was recorded over a shear-rate sweep from 1 to 100 $s^{-1}$ at three points per decade, giving seven points per sweep. The HV and LV resins showed a shear-rate-independent viscosity over this range, so the value reported for each is the mean over the sweep. The ELV resin reached a constant viscosity above about 20 $s^{-1}$. Its higher and more variable values at lower shear rates were attributed to the low torque measured at this viscosity, so its viscosity is reported at 100 $s^{-1}$. Every formulation was measured three times with a fresh sample loaded for each run ($n = 3$).

***Optical characterization:*** UV–Vis absorbance spectra were recorded from 400 to 700 nm on a GENESYS 10S spectrophotometer (Thermo Fisher Scientific) in poly(methyl methacrylate) cuvettes with a 10 mm path length. The refractive indices of the liquid photoresins and of the fully cured sacrificial material were measured at room temperature with an Abbe refractometer (WYA-2WAJ, Lichen, China). For the cured sacrificial material, rectangular specimens of 10 × 16 × 40 $mm^3$ were printed and measured.

***TVAM platforms:*** Two custom TVAM platforms were used, both projecting at 460 nm (full description in Note 6 and Figure S6, Supporting Information). Standalone prints and the simulation-validation experiments were made on a 4K DLP platform (15 µm pixel pitch, 65.5 mW $cm^{-2}$ at 100% intensity) with an index-matching bath and in situ shadowgraphy. SOVAM overprinting was done on a 1080p DLP platform (30 µm pixel pitch, 42.2 mW $cm^{-2}$ at 100% intensity) without an index-matching bath. One rotation comprised 360 frames at 30 frames $s^{-1}$ on the 4K platform and 720 frames at 60 frames $s^{-1}$ on the 1080p platform, giving 12 s per rotation on both. The standalone specimens in Figure 2 were printed on the 4K platform at 70–100% intensity for 36–96 s, and the parameters for all prints are listed in Tables S9–S11 (Supporting Information).

***Sacrificial-template overprinting (SOVAM):*** Sacrificial-template volumetric overprinting (SOVAM) combined LCD vat photopolymerization of a sacrificial template, TVAM overprinting of the surrounding geometry, and selective dissolution of the template (Figure 3a).

*(i) Template fabrication:* Templates were designed in SolidWorks and nTop. Each template was given a cap at its upper end, consisting of a cylindrical plug sized to the bore of the vial neck and a square flange with an orientation notch on its edge. The models were sliced in CHITUBOX (v3.2.0) and printed from the sacrificial resins on an LCD printer (Sonic Mighty Revo 14K, Phrozen, Taiwan) with a nominal XY pixel size of 16.8 × 24.8 µm, a layer thickness of 15 µm, and an exposure time of 3.8–4.2 s per layer. The printed templates were washed in IPA for 10 min in a washing unit (DF Wash, Raise3D) and post-cured at 50 °C for 30 min in Form Cure unit (Formlabs, USA).

*(ii) Template positioning:* Each printing vial was filled with 15 mL of the HV or LV resin at 50 °C, and the template was then inserted from the top. The plug fitted the vial neck and centered the template on the vial axis, while the flange rested on the vial rim, so the template hung in the resin without touching the bottom of the vial. The vials were not degassed after the template was inserted; instead, they were wrapped in aluminum foil and kept in the dark at room temperature for 24 h before printing.

*(iii) Overprinting:* The vial was mounted on the 1080p platform with the notch on the template cap facing the projector and the notched edge of the square flange parallel to the projector face. The optimized patterns were then projected at 60–87% intensity for 24–48 s, depending on the geometry (Table S11, Supporting Information).

*(iv) Washing and post-curing:* After printing, the composite parts were lifted out of the vial by the template cap, immersed in IPA for 6 min, and rinsed repeatedly with fresh IPA. They were then post-cured under nitrogen in an Otoflash G171 unit (NK-Optik, Germany) for 18 000 flashes, followed by 10 min under nitrogen with a 470 nm LED (SOLIS-470C, Thorlabs). Standalone TVAM prints were washed and post-cured in the same way.

(v) *Template removal:* The templates were dissolved in 5 wt% aqueous NaOH at 60 °C for 24 h, and the parts were then rinsed thoroughly with DI water. For the retained-feature demonstration, the dissolution step was omitted (Note 13, Supporting Information).

***Test structures:*** Nominal dimensions are given in Figure S10 and Note 10 (Supporting Information).

- *Negative-feature benchmark:* a cylinder 14 mm in diameter and 4 mm high containing holes from 4 mm down to 150 µm in diameter was printed separately by LCD printing and by standalone TVAM to compare the smallest open feature achievable with each method (Note 8, Supporting Information).

- *Internal lattices and cavities:* Schwarz lattice templates (10 mm diameter, 13 mm height, 5 mm unit cell, wall thicknesses of 150 and 250 µm) were overprinted to test thin negative features. A brain-shaped template positioned inside a David head was used to test a complex internal cavity.

- *Hollow pillars:* LCD-printed columns 0.5, 0.75, 1.0, and 1.5 mm in diameter and 8–11 mm high were overprinted with the LV resin and dissolved to leave hollow pillars.

- *Helical channels:* helical templates with a circular cross-section of 1.0 mm diameter, 5 mm pitch, and 15 mm height were overprinted with the LV resin and dissolved to give enclosed channels.

- *Surface texturing:* cylindrical substrates (11.5 mm diameter, 10 mm height) with surface channels 200, 250, and 350 µm wide and 250–400 µm deep were overprinted with the LV resin and dissolved.

- *Support-assisted printing:* LCD-printed columns were used as supports during TVAM printing of the ELV resin and as handles for the soft printed part (Note 12, Supporting Information).

- *Retained LCD features:* the LCD-printed part was left inside the TVAM-printed structure to form a two-material assembly (Note 13, Supporting Information).

***Optical microscopy:*** Overview images of the printed parts were recorded with a digital microscope (Dino-Lite Premier AM4113T). Feature dimensions were measured on images acquired with an optical microscope (Eclipse LV100ND, Nikon) under transmitted illumination with a 5× objective and an INFINITY1-2CB camera (Lumenera) controlled by INFINITY CAPTURE. The length scale was set in ImageJ from an image of a transparent calibration ruler taken at the same magnification, and all measurements were made in ImageJ [42]. Each feature was measured at five different locations.

***X-ray micro-computed tomography:*** Printed structures were scanned on a cone-beam µCT system (MILabs, the Netherlands) in Ultra Focus magnification mode with the Accurate scan mode. Projections were acquired over a full 360° rotation with an angular step of 0.25° (1440 projections, one projection per step) at a tube voltage of 50 kV and a tube current of 0.21 mA. Volumes were reconstructed with the MILabs reconstruction software at an isotropic voxel size of 20 µm and analyzed in Imalytics Preclinical (v2.1).

***Dimensional deviation analysis:*** Surface meshes from µCT were registered to the corresponding CAD meshes in CloudCompare (v2.14.beta). A coarse alignment by point-pair picking was followed by fine registration with the ICP algorithm, using the CAD mesh as the fixed reference, an RMS-difference convergence criterion of $10^{-5}$, and 100% final overlap. Signed cloud-to-mesh distances were then computed with the CAD geometry as the reference, and a Gaussian was fitted to each distance distribution (Figure 2). For the deviation maps, the mean and standard deviation of the fitted Gaussian are reported.

## 6 Photopolymerization modeling

The formulation adopted here follows the free-radical photopolymerization framework developed by Goodner et al. [43–45], and uses the free-volume-dependent oxygen-diffusion relation reported by El Halabi et al. [46]. The same physicochemical model is solved for the one-dimensional ATR-FTIR calibration and the three-dimensional TVAM simulations with differences in light field, geometry, and boundary conditions.

Upon irradiation, the photoinitiator undergoes initiator photolysis, producing primary radicals:

$$PI \xrightarrow{k_{h\nu}} 2R\cdot. \tag{5}$$

These primary radicals $R\cdot$ react with monomer $M$ to form the first propagating macroradical $P_1\cdot$, initiating chain growth:

$$R\cdot + M \xrightarrow{k_i} P_1\cdot, \tag{6}$$

where $PI$ denotes the photoinitiator, $k_{h\nu}$ is the rate constant for initiator photolysis, and $k_i$ is the rate constant to initiate the growing macroradical chain ($P_1\cdot$). In the propagation stage, propagating macroradicals $P_n\cdot$ grow by successive addition of monomer units as

$$P_n\cdot + M \xrightarrow{k_p} P_{n+1}\cdot, \tag{7}$$

where $k_p$ is the propagation rate constant. The growth of polymer chains can be terminated through two main pathways. The first is bimolecular termination, characterized by the rate constant $k_t$, which includes both combination, where two propagating macroradicals combine to form a single chain, and disproportionation, where two separate polymer chains are formed:

$$P_n \cdot + P_m \cdot \xrightarrow{k_t} P_{n+m} \; or \; P_n + P_m. \tag{8}$$

The second pathway is primary radical termination, with rate constant $k_{tp}$, in which a propagating macroradical is terminated by reaction with a primary radical:

$$P_n \cdot + R \cdot \xrightarrow{k_{tp}} P_n R. \tag{9}$$

Another reaction of significant importance in TVAM is inhibition, in which inhibitory species *Z*, typically molecular oxygen in free-radical photopolymerization, react with and quench active radicals as

$$R \cdot + Z \xrightarrow{k_z} RZ, \tag{10}$$

$$P_n \cdot + Z \xrightarrow{k_z} P_n Z, \tag{11}$$

where $k_z$ is the kinetic constant of inhibition.

In this study, both primary and propagating macroradicals are treated as a single species, denoted as $R \cdot$, for the sake of simplicity. Accordingly, Eqs. (5)-(11) can be simplified to

$$PI \xrightarrow{k_{hv}} 2R \cdot, \tag{12}$$

$$R \cdot + M \xrightarrow{k_p} R \cdot, \tag{13}$$

$$R \cdot + R \cdot \xrightarrow{k_t} IS, \tag{14}$$

$$R \cdot + Z \xrightarrow{k_z} IS, \tag{15}$$

in which *IS* stands for an inert species.

At any given time during the polymerization process, the monomer conversion X is obtained as

$$X = 1 - \frac{M}{M_0}, \tag{16}$$

where $M_0$ is the initial monomer concentration.

The rate constant of the photoinitiator photolysis reaction depends on both the light characteristics and the resin properties and can be expressed as

$$k_{h\nu} = 2.3\epsilon\psi\left(\frac{\lambda}{N_A h c_l}\right)I, \tag{17}$$

where $\lambda$ is the light wavelength, $N_A$ is Avogadro’s constant, $h$ is the Planck’s constant, $c_l$ is the speed of light, $\epsilon$ is the molar absorptivity of the initiator, $\psi$ is the quantum yield, and $I$ is the local intensity derived from optical calculations. The term in parentheses represents the inverse energy per mole of photons and is used to convert the unit of intensity from $W/m^2$ to $mol_{photons}/m^2$ per second. Irreversible initiator bleaching is treated separately through a dimensionless yield $\beta$, giving the bleaching coefficient $k_{\text{bl}} = \left(\frac{\beta}{\psi}\right)k_{h\nu}$. Thus, Eqs. (5) and (12) represent effective radical production at $2k_{h\nu}[PI]$, while initiator loss occurs at $k_{\text{bl}}[PI]$.

The kinetic constants of propagation and termination are dependent on both the conversion and temperature fields, and can be expressed as

$$k_p = \frac{k_{p0}\exp\left(\frac{-E_p}{RT}\right)}{1+\exp\left(A_p\left(\frac{1}{f}-\frac{1}{f_{cp}}\right)\right)}, \tag{18}$$

$$k_t = \frac{k_{t0}\exp\left(\frac{-E_t}{RT}\right)}{1+\left(\frac{R_{rd}k_p[M]}{k_{t0}\exp\left(-\frac{E_t}{RT}\right)}+\exp\left(-A_t\left(\frac{1}{f}-\frac{1}{f_{ct}}\right)\right)\right)^{-1}}, \tag{19}$$

where $k_{i0}$ represents the true kinetic constants in the absence of diffusional and thermal effects, $A_i$ are the pre-exponential factors that determine the rate of decrease in the diffusion-controlled regime, $E_i$ are the activation energies, and $f_{ci}$ are the critical fractional free volumes, where $i$ can be either $p$ or $t$, corresponding to propagation or termination, respectively. Additionally, $R$ is the universal gas constant, $T$ is the temperature, $f$ is the fractional free volume, and $[M]$ is the concentration of unreacted C=C groups.

For the inhibitor species considered in this study, namely molecular oxygen, it is assumed that the kinetic behavior is not affected by changes in free volume due to its small size and high mobility. Accordingly, the temperature dependence of the inhibition rate constant is given by

$$k_z = k_{z0} \exp(-\frac{E_z}{RT}), \tag{20}$$

where $k_{z0}$ and $E_z$ are the pre-exponential factor and the activation energy of the inhibition reaction, respectively.

In Eqs. (18) and (19), the fractional free volume $f$ depends on the monomer and polymer fractional free volumes, $f_m$ and $f_p$, respectively, as well as the monomer volume fraction $\phi_m$ as

$$f = f_m \phi_m + f_p (1 - \phi_m), \tag{21}$$

where the monomer fractional free volume can be expressed in terms of monomer conversion $X$ as

$$\phi_m = \frac{1 - X(t)}{1 - X(t) + \frac{\rho_m}{\rho_p} X(t)}, \tag{22}$$

in which $\rho_m$ and $\rho_p$ are the densities of monomer and polymer, respectively.

The fractional free volumes of monomer and polymer are themselves temperature-dependent and can be expressed as

$$f_i = 0.025 + \alpha_i (T - T_{g,i}), \tag{23}$$

where $i$ can be $m$ or $p$, corresponding to monomer or polymer, $\alpha_i$ is the thermal expansion coefficient, and $T_{g,i}$ is the glass transition temperature.

The critical fractional free volumes are also temperature-dependent and are given by

$$\frac{1}{f_{c,i}} = \frac{1}{f_{c,i}^{ref}} + \frac{E_i}{A_i R}(\frac{1}{T} - \frac{1}{T^{ref}}), \tag{24}$$

where $f_{c,i}^{ref}$ is the reference critical fractional free volume of the monomer or polymer at the reference temperature $T^{ref}$.

The photopolymerization reactions are highly exothermic, leading to a rise in temperature within the domain. This temperature increase, in turn, accelerates the reaction rates, making it essential to solve the energy equation:

$$\rho C_p \frac{dT}{dt} = \nabla . (k_{th} \nabla T) + R_p \Delta H_p + \epsilon I[PI], \tag{25}$$

in which $k_{th}$ is the thermal conductivity, $\Delta H_p$ is the heat of polymerization, $R_p$ is the rate of monomer consumption, and [PI] is the photoinitiator concentration.

To track the concentrations of individual species throughout the process, the species balance equations must be solved. The temporal change in concentration of species $j$ arises from both chemical reactions and mass transport:

$$\frac{dc_j}{dt} = \nabla . \left(D_{c_j} \nabla c_j\right) + S_{I,j} - S_{O,j}, \tag{26}$$

where $c_j$ is the concentration of species $j$, $D_{c_j}$ is its diffusion coefficient, and $S_{I,j}$ and $S_{O,j}$ are the source and sink terms due to chemical reactions, respectively. The first term on the right-hand side represents diffusion.

During polymerization, concentration gradients develop within the resin, driving mass transport. By neglecting sedimentation and convective flows and assuming a fully solid-like rotational flow, diffusion becomes the dominant transport mechanism. That’s why the diffusion transport mechanism is the only mass transport mechanism that is used in Eq. (26).

Furthermore, the high viscosity of TVAM resins and the large molecular sizes of most species result in very small diffusion coefficients. Molecular oxygen, however, is an exception: it is smaller and more mobile, with a significantly higher diffusion coefficient. Accordingly, the diffusion term is retained only for oxygen and neglected for all other species.

The oxygen diffusivity follows the normalized free-volume relation used by El Halabi et al. [46]:

$$D_z = D_{z0} \exp\left(-A_z\left(\frac{1}{f} - \frac{1}{f_{ref}}\right)\right), \tag{27}$$

where $D_z$ is the diffusion coefficient of oxygen, $D_{z0}$ is the oxygen diffusivity in the initial resin, $f_{ref}$ is the free volume evaluated at the initial polymerizable-group concentration and temperature, and $A_z$ is the dimensionless free-volume sensitivity parameter.

## Supporting Information

Supporting Information is available from the Wiley Online Library or from the author.

## Acknowledgements

The authors thank Bin Wang for his assistance with the refractive index measurements used for optical calibration (Section S2, Supporting Information). The authors used GPT-6.2 Astra (OpenAI, 2026) to improve the clarity, coherence, and readability of the manuscript and to refine the visual presentation of the schematics in Figures 1a, 1c, and 3a. The authors reviewed the revised text and figures for scientific accuracy and approved the final versions.

This research received no external funding.

## Conflict of Interest

S.K.H., H.S., and A.I. declare that a patent application (EP26224286) has been filed relating to the methods described in this work. The remaining authors declare no competing interests.

## Author Contributions

**S.K.H.:** conceptualization (equal); methodology (equal); investigation (lead); formal analysis (equal); validation (equal); visualization (equal); data curation (equal); writing – original draft (equal). **H.S.:** conceptualization (equal); methodology (equal); software (lead); formal analysis (equal); validation (equal); visualization (equal); data curation (equal); writing – original draft (equal). **A.S.S.:** investigation (supporting); visualization (supporting); data curation (supporting). **R.S.:** methodology (supporting); software (supporting); writing – review and editing (supporting). **J.L.N.:** investigation (supporting); resources (supporting); writing – review and editing (supporting). **J.S.:** supervision (supporting); writing – review and editing (supporting). **J.R.F.:** supervision (supporting); writing – review and editing (supporting). **W.Y.:** supervision (supporting); writing – review and editing (supporting). **K.A.:** supervision (supporting); writing – review and editing (supporting); resources (supporting). **A.I.:** supervision (supporting); writing – review and editing (supporting); resources (supporting); project administration (supporting).

## Data and Software Availability Statement

The data and software that support the findings of this study are available from the corresponding author upon reasonable request.

# Supplementary Information: High-fidelity dynamic tomographic volumetric printing and sacrificial overprinting

Seyyed Kaveh Hedayati[1,4†], Hossein Safari[2†*], Anjana Sri Sai[1], Roozbeh Salajeghe[1], Javier Lopez Navas[1], Jon Spangenberg[1], Jeppe Revall Frisvad[3], Wei Yan[2], Kristoffer Almdal[2], Aminul Islam[1,4**]

*[1] Department of Civil and Mechanical Engineering, Technical University of Denmark, 2800 Kgs. Lyngby, Denmark.*

*[2] Department of Chemistry, Technical University of Denmark, 2800 Kgs. Lyngby, Denmark.*

*[3] Department of Applied Mathematics and Computer Science, Technical University of Denmark, 2800 Kgs. Lyngby, Denmark.*

*[4] Centre for Acoustic-Mechanical Microsystems (CAMM), Technical University of Denmark, 2800 Kgs. Lyngby, Denmark.*

† Seyyed Kaveh Hedayati and Hossein Safari contributed equally to this work.

To whom correspondence should be addressed (*hossa@dtu.dk **mais@dtu.dk)

# Supplementary Note 1: TVPSim

*Numerical solution: TVPSim* was developed in Python to solve the coupled photopolymerization and heat-transfer model on a cell-centered Cartesian grid. Each resin cell stores the concentration of unreacted polymerizable C=C groups $M$, photoinitiator $PI$, dissolved oxygen $Z$, lumped active radicals $R$, and temperature $T$. Concentrations are expressed in mol $m^{-3}$ and temperature in K. Spatial transport is retained only for oxygen and heat. A conservative finite-volume discretization is used, with centered differences across cell faces (see Figure S1). For a transported scalar $q$ and diffusivity $a$, the discrete operator is

$$(L_a q)_i = \sum_{j \in \mathcal{N}(i)} \frac{a_{ij}}{d_{ij}^2} \left(q_j - q_i\right). \tag{S1}$$

Here $\mathcal{N}(i)$ denotes the face-sharing neighbors of cell $i$, and $d_{ij}$ is the center-to-center distance. Face diffusivities are harmonic means, $a_{ij} = \frac{2a_i a_j}{a_i + a_j}$, ensuring equal and opposite fluxes between adjacent cells. Closed container and resin-mask faces have zero normal oxygen and heat flux. Prescribed fixed or transfer boundaries are applied at cell faces when required. The one-dimensional calibration uses the corresponding face-flux discretization and direct tridiagonal transport solve, with its boundary conditions specified below.

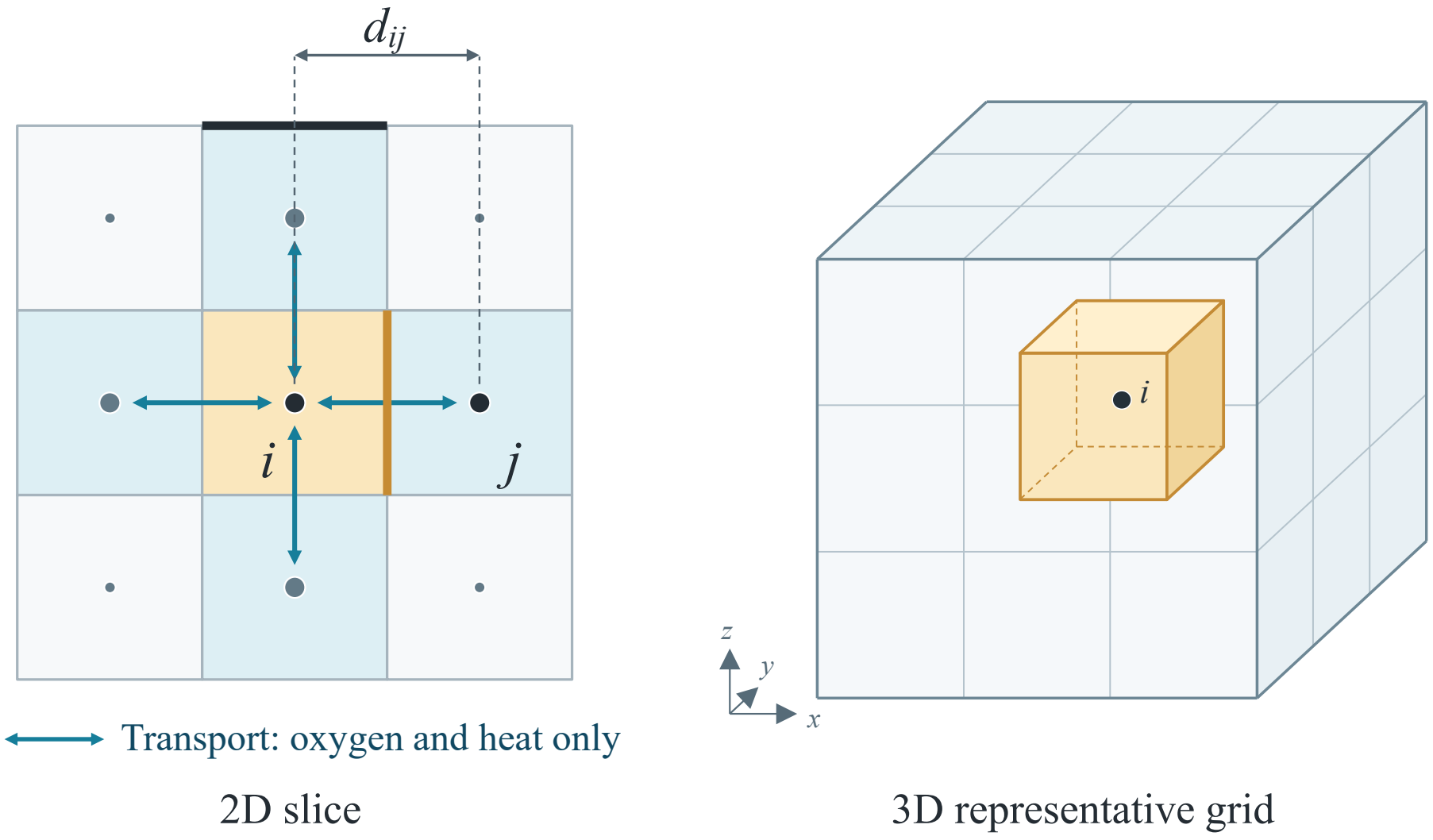

**Figure S1.** Schematic of the cell-centered Cartesian grid used for finite-volume discretization in *TVPSim*. Arrows indicate oxygen and heat transport between face-sharing cells, with $\boldsymbol{d_{ij}}$ denoting the center-to-center distance between cells (i) and (j). The orange line highlights their shared face.

Writing the local reactions and transport separately gives

$$\frac{\partial u}{\partial t} = \mathrm{F}(u; I) + \mathrm{D}(u), \qquad u = (M, PI, Z, R, T). \tag{S2}$$

The local fluence-rate field $I^n$ is supplied by the optical calculation and held fixed within each optical frame. Time steps are limited to 0.05 s in the three-dimensional examples and terminate at frame boundaries, projection stop, and specified output times. Reaction and transport are advanced by an operator composition [1] with diffusion half-steps surrounding a full reaction step. With $\delta = \frac{\Delta t}{2}$, the update is

$$u^{(1)} = \mathcal{T}_z(\delta)\mathcal{T}_y(\delta)\mathcal{T}_x(\delta)u^n, \tag{S3a}$$

$$u^{(2)} = u^{(1)} + \Delta t\, \mathrm{F}\left(u^{(2)}; I^n\right), \tag{S3b}$$

$$u^{n+1} = \mathcal{T}_x(\delta)\mathcal{T}_y(\delta)\mathcal{T}_z(\delta)u^{(2)}. \tag{S3c}$$

The operator $\mathcal{T}_\ell$ denotes one backward-Euler transport solve in direction $\ell$; thus the first half-step follows $x, y, z$ and the second reverses this order. Oxygen diffusivity is evaluated at the beginning of each transport half-step and held fixed across its directional solves. It is therefore refreshed after reaction. Although the ordering is symmetric, backward Euler and directional factorization give first-order accuracy in time. For the local reaction update, superscripts $-$ and $+$ denote the entering and leaving states, and $h = \Delta t$, so that

$$u^{+} = u^{-} + h\,\mathrm{F}(u^{+}; I). \tag{S4}$$

The effective radical-generation coefficient $k_{h\nu}$ is defined in the main manuscript. Initiator bleaching uses $k_{\mathrm{bl}} = \left(\frac{\beta}{\psi}\right) k_{h\nu}$, allowing the disappearance yield $\beta$ to differ from the fitted initiation coefficient $\psi$. Absorbed-light heating is $Q_{\mathrm{abs}}^{+} = 2.3\epsilon I PI^{+}$, with the molar absorptivity expressed in SI units. The local backward-Euler balances are

$$PI^{+} = PI^{-} - hk_{\mathrm{bl}}PI^{+}, \tag{S5}$$

$$R^{+} = R^{-} + h(2k_{h\nu}PI^{+} - 2k_t(u^{+})(R^{+})^2 - k_z(u^{+})R^{+}Z^{+}), \tag{S6}$$

$$M^{+} = M^{-} - hk_p(u^{+})R^{+}M^{+}, \tag{S7}$$

$$Z^{+} = Z^{-} - hk_z(u^{+})R^{+}Z^{+}, \tag{S8}$$

$$T^{+} = T^{-} + \frac{h}{\rho C_p}\left(\Delta H_p k_p(u^{+})R^{+}M^{+} + Q_{\mathrm{abs}}^{+}\right). \tag{S9}$$

The reaction solve couples radical production, oxygen inhibition, and conversion-dependent rate coefficients. Starting from the entering monomer concentration and temperature, each outer iteration evaluates $k_p, k_t, k_z$ at the current guesses. Photoinitiator depletion is evaluated directly, and oxygen is eliminated analytically as a function of the candidate radical concentration $r$:

$$PI^{+} = \frac{PI^{-}}{1 + hk_{\mathrm{bl}}}, \tag{S10}$$

$$Z(r) = \frac{Z^{-}}{1 + hk_z^m r}. \tag{S11}$$

Defining $S = R^- + 2hk_{h\nu}PI^+$, the radical and oxygen balances reduce to a single scalar equation with coefficients fixed at outer iteration $m$:

$$G(r) = r - S + \frac{hk_z^m rZ^-}{1 + hk_z^m r} + 2hk_t^m r^2 = 0. \tag{S12}$$

For nonnegative concentrations and rate coefficients, $G$ is strictly increasing and its physical root lies in $0 \leq r \leq S$. A safeguarded Newton iteration with bisection within this bracket gives $R^+ = r$, after which $Z^+ = Z(r)$. Monomer and temperature are then updated as

$$M^+ = \frac{M^-}{1 + hk_p^m R^+}, \tag{S13}$$

$$T^+ = T^- + \frac{\Delta H_p(M^- - M^+) + hQ_{\mathrm{abs}}^+}{\rho C_p}. \tag{S14}$$

The temperature update uses the number of C=C groups consumed during the same reaction step, preserving consistency between chemical conversion and polymerization heat release. Kinetic coefficients are reevaluated at the candidate state before convergence is assessed.

The absolute residuals of the monomer, radical, and oxygen balances are normalized by $M_0$, $S$, and $Z^-$, respectively, with a floor of $10^{-24}$ mol $m^{-3}$ for the latter two denominators. Calling these normalized residuals $\eta_{\mathrm{M}}, \eta_{\mathrm{R}}, \eta_{\mathrm{Z}}$, the local reaction update is accepted when

$$\eta_{\mathrm{rxn}} = \max(\eta_{\mathrm{M}}, \eta_{\mathrm{R}}, \eta_{\mathrm{Z}}) < 10^{-8}. \tag{S15}$$

At most 60 outer reaction iterations are allowed. A failed reaction or transport acceptance check restores the saved state of the current step group and repeats that group with halved time increments, allowing up to five halvings. The state is accepted only after the checks pass. During transport, each directional operator advances $q \in \{Z, T\}$ with $a \in \{D_z, \alpha_{th}\}$, where $\alpha_{th} = \frac{k_{th}}{\rho C_p}$. For a transport increment $\delta$,

$$\left(\mathbf{I} - \delta L_{a,\ell}\right)q^* = q^{\mathrm{in}} + \delta b_{a,\ell}. \tag{S16}$$

Here the bold identity operator and directional face-flux matrix act on one grid line, and $b_{a,\ell}$ contains any prescribed boundary contribution. The three-dimensional diffusion solve is factorized into these directional systems. Each line is tridiagonal:

$$A_i q_{i-1}^* + B_i q_i^* + C_i q_{i+1}^* = d_i. \tag{S17}$$

For an interior cell, $A_i = -\frac{\delta a_{i,i-1}}{\Delta \ell^2}$, $C_i = -\frac{\delta a_{i,i+1}}{\Delta \ell^2}$, $B_i = 1 - A_i - C_i$, and $d_i = q_i^{\mathrm{in}}$. Boundary conditions modify the corresponding diagonal and right-hand side. Direct line solves use Thomas elimination or parallel cyclic reduction. Eligible accelerated transport and mixed-precision correction solves are checked against the original double-precision system $A_\ell q^* = d$, using

$$\eta_{\mathrm{lin}} = \mathrm{max}_i \frac{|(A_\ell q^* - d)_i|}{\max\left(\left|q_i^{\mathrm{in}}\right|, q_{\mathrm{ref}}\right)} \leq 10^{-12}. \tag{S18}$$

The reference scale $q_{\mathrm{ref}}$ is based on the initial and boundary oxygen levels for oxygen transport and is 1 K for heat transport. For eligible coefficients, bounded local oxygen iteration and a truncated inverse for constant-coefficient, no-flux thermal lines provide efficient alternatives to the general line solvers.

*GPU acceleration:* The numerical updates were implemented with GLSL compute shaders. Reaction updates were local to each resin voxel, while transport was parallelized over independent lines or local workgroups. Dependent dispatches were separated by memory barriers. All five evolving state fields remained in double-precision GPU buffers, while the prescribed optical input was stored in single precision. After projection stop, the light source was set to zero, and the remaining reaction and transport processes continued to the final requested time. Conversion was evaluated as $X = 1 - \frac{M}{M_0}$, and the calibrated refractive-index (RI) relation was applied algebraically to the conversion snapshots for subsequent optical calculations.

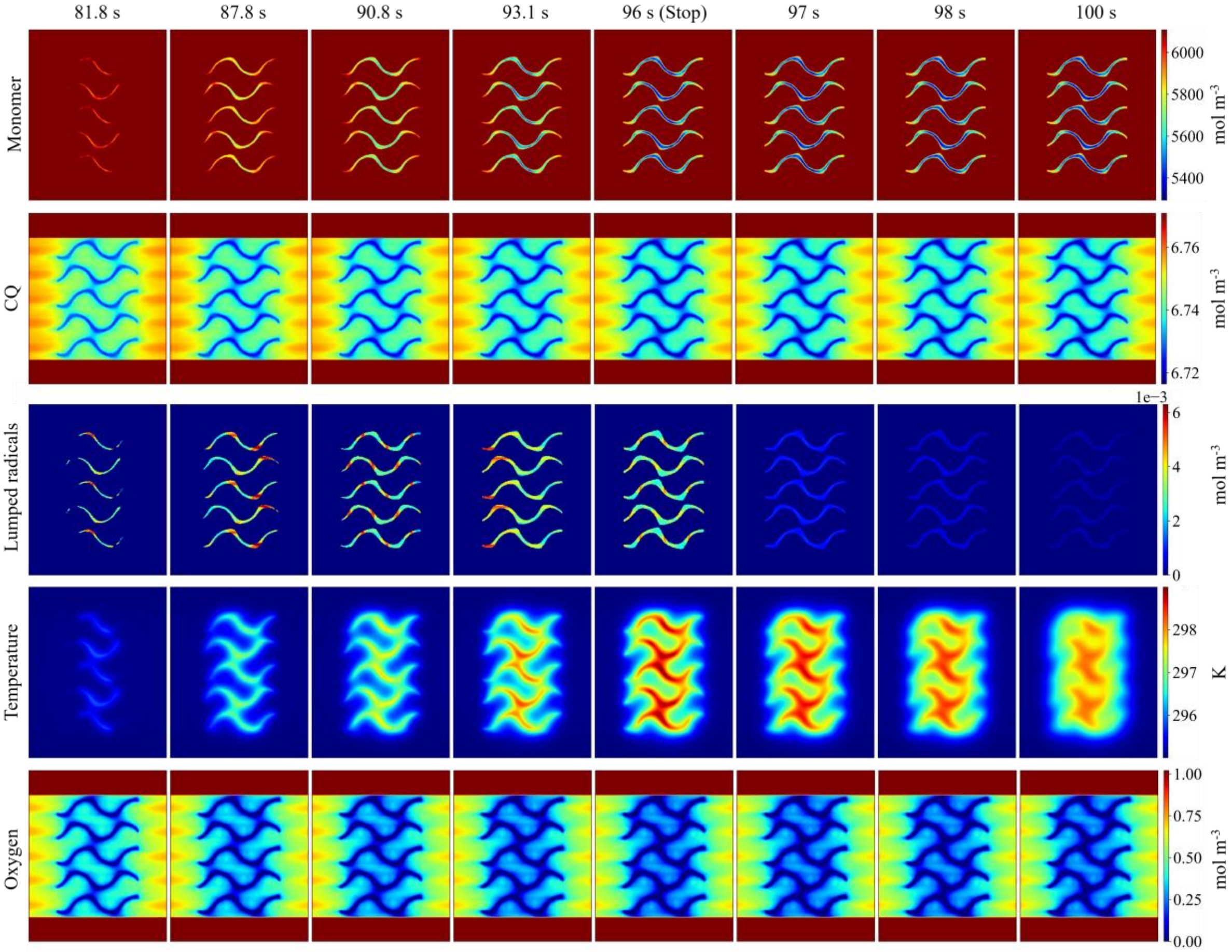

**Figure S2.** Simulated photopolymerization dynamics for the gyroid geometry shown in Figure 2d using the static light patterns. Light exposure ends at 96 s, while dark polymerization continues until 100 s. The simulation was performed on an NVIDIA GeForce RTX 3060 GPU, with a total computational time of approximately 1321 s.

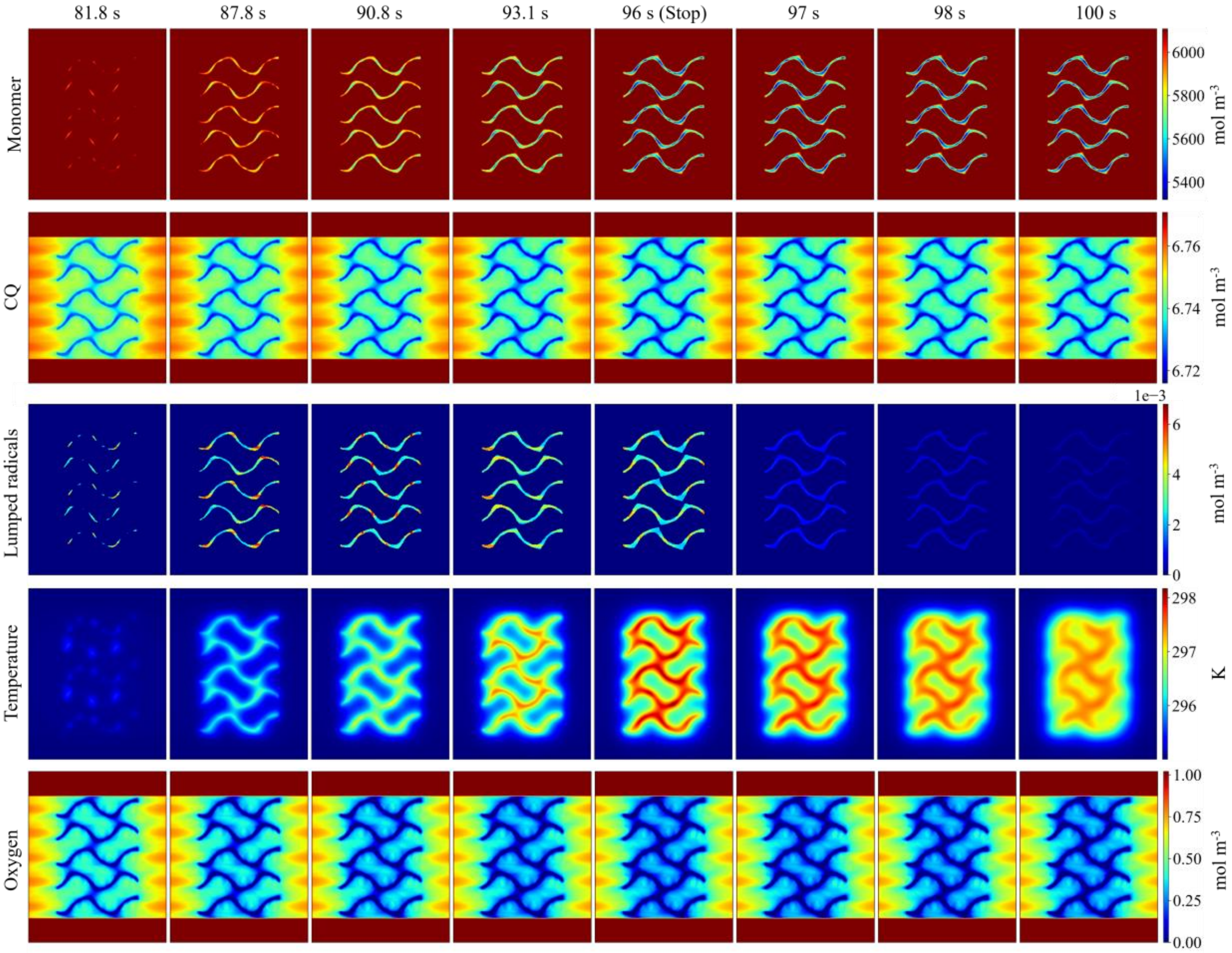

**Figure S3.** Simulated photopolymerization progress for the gyroid geometry shown in Figure 2d using the dynamic light patterns. Light exposure ends at 96 s, while dark polymerization continues until 100 s. The simulation was performed on an NVIDIA GeForce RTX 3060 GPU, with a total computational time of approximately 1479 s.

# Supplementary Note 2: Model calibration

*FTIR characterization:* Double-bond conversion was measured in situ by attenuated-total-reflectance Fourier-transform infrared (ATR-FTIR) spectroscopy using a PerkinElmer Spectrum 100 instrument equipped with a diamond ATR crystal. A conical holder, 3 mm wide at the bottom, 5.5 mm at the top, and 1.6 mm high, was placed on the crystal. Approximately 50 μL of resin was added, forming a drop above the rim. The sample was illuminated from the free surface using a 465 nm LED (Jred, China) at a measured irradiance of 10 mW $cm^{-2}$. The absorption coefficient at 460 nm was determined independently by UV–Vis spectroscopy.

*Numerical setting:* The measured conversion values were represented using a one-dimensional, 0.5 mm resin slab discretized into 150 uniform finite-volume cells. To reproduce the ATR-FTIR measurement, the model observable was defined as the average conversion within the 20 μm layer adjacent to the ATR crystal. No-flux conditions were imposed for oxygen at both boundaries. The illuminated surface was thermally insulated, whereas the ATR boundary was maintained at 295 K. The initial and reference temperatures were both 295 K, and the maximum time step was 0.10 s.

*Parameter selection:* Six effective parameters were estimated: the initiation coefficient $\psi$, the reference propagation coefficient $k_{p,ref}$, and the free-volume parameters $A_p$, $A_t$, $f_{c,p}$ and $f_{c,t}$. Together, these parameters govern the induction period, propagation, and conversion-dependent kinetic transitions. Initial monomer and photoinitiator concentrations, optical inputs, and transport and thermal parameters were fixed at the values listed in Table S1. The initial oxygen concentration was also fixed, based on its measured solubility in TEGDMA ($4.85 \times 10^{-3}$ mol $L^{-1}$ $atm^{-1}$), together with the reference termination and oxygen-quenching rates, thereby limiting compensation among unobserved radical and oxygen scales. The CQ disappearance yield $\beta$ was specified independently of $\psi$. Because calibration was performed at a single temperature, the activation energies were set to zero and the fitted reference rates therefore represent effective reaction rate constants.

*Optimization:* The six fitted parameters were optimized in natural-log coordinates within the bounds specified in Table S1. Bounded nonlinear least squares was solved using the trust-region reflective algorithm, with the equally weighted sum of squared conversion residuals as the objective function. We first estimated the initiation coefficient from the low-conversion observations ($X \leq 0.03$), then fitted the remaining five parameters to the full conversion trace. The fitted parameters remain conditional on the fixed model inputs and should therefore be interpreted as effective rather than uniquely identifiable microscopic kinetic constants.

*Refractive-index calibration:* Refractive index was measured using an Abbe refractometer (Anton Paar, Austria) at seven conversion states and nine wavelengths between 436.6 and 655.7 nm. At 460 nm, a quadratic least-squares fit was used to establish the relationship between conversion and refractive index over the measured conversion range. This calibration was subsequently applied to the simulated conversion fields to generate the corresponding RI maps.

**Table S1:** Calibrated parameters and fixed model inputs

| Parameter | Unit | Value | Search bounds |
| --- | --- | --- | --- |
| **Fitted parameters (this study)** | | | |
| $\psi$ | — | 0.8428 | 0.02–1 |
| $k_{p,ref}$ | $m^3\ mol^{-1}\ s^{-1}$ | 1.8681 | 0.05–5000 |
| $A_p$ | — | 6.0683 | 0.10–8 |
| $A_t$ | — | 16.015 | 0.15–40 |
| $f_{c,p}$ | — | 0.056157 | 0.035–0.10 |
| $f_{c,t}$ | — | 0.055517 | 0.035–0.10 |
| **Fixed kinetic, transport, thermal and optical inputs** | | | |
| $k_{t,ref}$ | $m^3\ mol^{-1}\ s^{-1}$ | 406.3[b] | — |
| $k_{z,ref}$ | $m^3\ mol^{-1}\ s^{-1}$ | $4.0 \times 10^5$[b] | — |
| $\beta$ | — | 0.07[c] | — |
| $E_p$, $E_t$, $E_z$ | $J\ mol^{-1}$ | 0, 0, 0[a] | — |
| $A_z$ | — | 0.037628[d] | — |
| $R_{rd}$ | $m^3\ mol^{-1}$ | 0.004[b] | — |
| $D_{z,0}$ | $m^2\ s^{-1}$ | $3.34 \times 10^{-11}$[b] | — |
| $\alpha_M$ | $K^{-1}$ | $5.0 \times 10^{-4}$[b] | — |
| $\alpha_P$ | $K^{-1}$ | $7.5 \times 10^{-5}$[b] | — |
| $T_{g,m}$ | K | 213[b] | — |
| $T_{g,p}$ | K | 261[b] | — |
| $\rho_M$ | $kg\ m^{-3}$ | 1125.44[a] | — |

| Parameter | Unit | Value | Search bounds |
|---|---|---|---|
| $\rho_P$ | $\text{kg m}^{-3}$ | 1210[a] | — |
| $\rho C_p$ | $\text{J m}^{-3}\ \text{K}^{-1}$ | $1.913 \times 10^6$[a] | — |
| $\Delta H_p$ | $\text{J mol}^{-1}$ | $5.78 \times 10^4$[b] | — |
| $k_{th}$ | $\text{W m}^{-1}\ \text{K}^{-1}$ | 0.20[b] | — |
| $\varepsilon_{460}$ | $\text{L mol}^{-1}\ \text{cm}^{-1}$ | 46.0[c] | — |
| $\mu_{460}$ | $\text{m}^{-1}$ | 71.7156[a] | — |
| $\lambda$ | nm | 460[a] | — |
| **Fixed initial and reference conditions** | | | |
| $M_0$ | $\text{mol m}^{-3}$ | 6107.94[a] | — |
| $PI_0$ | $\text{mol m}^{-3}$ | 6.77081[a] | — |
| $Z_0$ | $\text{mol m}^{-3}$ | 1.02[a] | — |
| $T_0, T_{ref}$ | K | 295, 295[a] | — |

[a] Inputs measured, calculated or specified for the present formulation and experiment; $\mu_{460}$ was measured by UV–Vis spectroscopy.

[b] Adopted from Weisgraber et al. [2].

[c] Adopted from Chen et al. [3]

[d] Adopted from El Halabi et al. [4] .

# Supplementary Note 3: Projection computation

All CAD models were voxelized using *Voxelerate* [5], and projection patterns and optical dose distributions were calculated using *TomoPrint* [6]. The dynamic calculation used a prescribed history of polymerization-induced RI changes, whereas overprinting used a fixed refractive component. The shared notation is defined in Table S2; the forward and backward algorithms are given separately for the two procedures in Tables S3–S6.

**Table S2:** Symbol definitions for the projection algorithms in Tables S3–S6

| Symbol | Type | Description |
| --- | --- | --- |
| $t_j, \theta_j$ | s, rad | Absolute exposure time and rotation angle of view j. |
| $P, \tilde{P}$ | pattern stacks | Nonnegative patterns and signed projection accumulators before clipping. |
| $n_j$ | RI field | RI state evaluated for projection view j. |
| $q, a, v, N_s$ | indices, count | Projector-pixel, subpixel-ray and voxel indices, and number of rays per pixel. |
| $A_q, V, b_v$ | $mm^2$, $mm^3$, scalar | Reference-plane pixel area, voxel volume, and trilinear basis weight of voxel v. |
| $h$ | mm | Accepted ray-segment length. |
| $\mathbf{f}_n$ | $mm^{-1}$ | Eikonal tangent derivative evaluated in RI field n. |
| $\mathbf{r}_m, \hat{\mathbf{s}}_m$ | position, tangent | Midpoint ray position and unit tangent used by RK2. |
| $\omega$ | $[0,1]$ | Relative ray power, including container transmission and attenuation before the current segment. |
| $c$ | scalar | Unit-duration transport coefficient of the current ray segment. |
| $\mathrm{RK2}_h[n]$ | operation | Midpoint step in Table S3, using field n; returns $(\mathbf{r}_m, \mathbf{r}, \mathbf{u})$ for the segment and its advanced ray state. |

## *Dynamic light pattern generation*

For each geometry, we optimized one angular sequence for homogeneous, unpolymerized resin under ideal index matching between the surrounding medium, vial wall, and resin. The static sequence was repeated on successive rotations. Linear ray tracing used Beer–Lambert attenuation with absorption coefficient $\mu$. The optical and photopolymerization calculations shared the same voxel grid.

The measured grayscale–irradiance response (Figure S7b) set the projector-plane irradiance for each static pattern. Backprojection gave the three-dimensional local fluence rate for each angle.

These fields, their frame durations, and the projection schedule provided the inputs for the first *TVPSim* simulation. The accumulated fluence $H$ was calculated over all projected frames as

$$H(\mathbf{r}) = \sum_j \Phi_j(\mathbf{r})\, \Delta t_j. \tag{S19}$$

Here $\Phi_j$ is the local fluence rate during projection frame $j$, and $\Delta t_j$ is its duration. Fluence rates in $mW\ cm^{-2}$ integrated over seconds give accumulated fluence in $mJ\ cm^{-2}$.

*TVPSim* predicted the conversion field $X(\mathbf{r}, t)$ under the static projections. The measured conversion–RI relation gave the initial RI history at the projection wavelength as

$$n(\mathbf{r}, t) = -0.0177X(\mathbf{r}, t)^2 + 0.0221X(\mathbf{r}, t) + 1.5377. \tag{S20}$$

The coefficients were fitted to RI measurements at 460 nm, with $X$ expressed as a fraction. In both photopolymerization simulations, we scaled the per-frame fluence rates by a spatially uniform dose factor to match the predicted polymerization onset, $t_{\mathrm{on}}$, to that observed by shadowgraphy (Supplementary Note 4).

Conversion fields were saved at every fourth projection time from polymerization onset until illumination ceased. For intermediate frames, Eq. (S20) was applied to the conversion interpolated linearly between the neighboring snapshots at $t_a$ and $t_b$ according to

$$\begin{gathered} X(\mathbf{r}, t) = (1 - \eta)X(\mathbf{r}, t_a) + \eta X(\mathbf{r}, t_b), \\ \eta = \frac{t - t_a}{t_b - t_a}, \qquad t_a \le t \le t_b. \end{gathered} \tag{S21}$$

Before $t_{\mathrm{on}}$, the resin was represented by its homogeneous initial RI, $n_0$, and linear ray tracing was used. Thereafter, rays were traced through the reconstructed RI field, which was held stationary during its associated projection frame. With ray position $\mathbf{r}$, arclength $s$, and unit tangent $\hat{\mathbf{s}}$, trajectories satisfied the eikonal ray equation:

$$\frac{\mathrm{d}\mathbf{r}}{\mathrm{d}s} = \hat{\mathbf{s}}, \qquad \frac{\mathrm{d}\hat{\mathbf{s}}}{\mathrm{d}s} = \frac{\nabla n - \hat{\mathbf{s}}(\hat{\mathbf{s}} \cdot \nabla n)}{n}. \tag{S22}$$

A normalized midpoint second-order Runge–Kutta (RK2) scheme integrated Eq. (S22). At the initial and midpoint ray positions, RI was evaluated by trilinear interpolation. Its gradient $\nabla n$ was calculated locally on the GPU by differentiating that same interpolant in physical coordinates.

Object-space model optimization (OSMO) [7] used the initial RI history to optimize the dynamic patterns over the full exposure. Forward projection integrated the signed model $m$ along ray paths, and backward projection replayed those paths to distribute light to voxels. The operators shared trilinear weights and segment factors for attenuation, path length, subpixel sampling, and projector-pixel area relative to voxel volume.

For view $j$, $\mathcal{A}_j$ is the unit-duration forward operator and $\mathcal{A}_j^{\mathsf{T}}$ its matched transpose. Iteration $k$ gave nonnegative patterns $P_j^{(k)}$ and normalized accumulated reconstruction $D^{(k)}$:

$$
\begin{gathered}
P_j^{(k)} = \left[\mathcal{A}_j m^{(k)}\right]_+, \\
D^{(k)} = \mathcal{N}\left[\sum_j w_j\, E_{\mathrm{ref}} \mathcal{A}_j^{\mathsf{T}} P_j^{(k)}\right].
\end{gathered}
\tag{S23}
$$

Here $[q]_+ = \max(q, 0)$, $w_j$ is the exposure-duration weight, and $E_{\mathrm{ref}}$ is the reference-plane irradiance for a unit linear command. The operator $\mathcal{N}$ normalizes by the maximum over the active resin domain $\Omega$. Duration and reference irradiance entered once during backward accumulation.

The model was updated by simultaneous correction of excess void dose and insufficient target dose:

$$
m^{(k+1)} = m^{(k)} - g_v \chi_v \left[D^{(k)} - D_v\right]_+ + g_g \chi_g \left[D_g - D^{(k)}\right]_+. \tag{S24}
$$

The disjoint masks $\chi_v$ and $\chi_g$ identify void and target voxels. Both dynamic printing and overprinting used void and gel thresholds $D_v = 0.85$ and $D_g = 0.90$, with update gains $g_v = g_g = 1$. These thresholds apply to the normalized reconstruction and do not represent calibrated material cure doses.

**Table S3:** Forward projection for dynamic light pattern generation

**Dynamic forward projection**

**input:** $m, (t_j, \theta_j)$, conversion history and calibration, grid/projector geometry, $\mu, h, N_s$.

**output:** $P = \{P_j\}$.

$$\mathbf{f}_n(\mathbf{r}, \hat{\mathbf{s}}) \leftarrow \left[\nabla n(\mathbf{r}) - \hat{\mathbf{s}}\left(\hat{\mathbf{s}} \cdot \nabla n(\mathbf{r})\right)\right]/n(\mathbf{r})$$

**for each** projection view $j$ **do**

$n_j \leftarrow n_0$ **if** $t_j < t_{\mathrm{on}}$; **else** $n_j \leftarrow n\left(\mathrm{interpolate}(X, t_j)\right)$

$$\tilde{P}_j \leftarrow 0$$

**for each** projector ray $(q, a)$ **do**

Launch at $\theta_j$; initialize $(\mathbf{r}, \hat{\mathbf{s}}, \omega)$ at the optical-grid entry.

**while** the ray is inside the optical domain **do**

$$\mathbf{r}_m \leftarrow \mathbf{r} + (h/2)\hat{\mathbf{s}}; \quad \mathbf{u}_m \leftarrow \mathrm{normalize}\left[\hat{\mathbf{s}} + (h/2)\mathbf{f}_{n_j}(\mathbf{r}, \hat{\mathbf{s}})\right]$$

$$c \leftarrow \omega \mathrm{exp}(-\mu h/2) h A_q/(N_s V)$$

$$\tilde{P}_j(q) \leftarrow \tilde{P}_j(q) + c \sum_v b_v(\mathbf{r}_m) m_v; \quad \omega \leftarrow \omega \mathrm{exp}(-\mu h)$$

$$(\mathbf{r}, \hat{\mathbf{s}}) \leftarrow \left(\mathbf{r} + h\hat{\mathbf{s}}_m, \mathrm{normalize}\left[\hat{\mathbf{s}} + h\mathbf{f}_{n_j}(\mathbf{r}_m, \hat{\mathbf{s}}_m)\right]\right)$$

**end while**

**end for**

$$P_j \leftarrow \left[\tilde{P}_j\right]_+$$

**end for; return** $P$.

**Table S4:** Matched backward projection and OSMO for dynamic light patterns

**Dynamic backward projection and OSMO**

**input:** $m^{(0)} = 0$ outside $\Omega$; $\chi_v, \chi_g, w_j, E_{\mathrm{ref}}, D_v, D_g, g_v, g_g$; optics as in Table S3.

**output:** $m, P, H, D$.

**function** $\mathrm{Backward}(P)$

$$H \leftarrow 0$$

**for each** view $j$, ray $(q, a)$, and segment $(\mathbf{r}_m, c)$ retraced as in Table S3 **do**

$$H_v \leftarrow H_v + w_j E_{\mathrm{ref}} P_j(q) c\, b_v(\mathbf{r}_m) \quad \text{for all neighboring voxels } v$$

**end for**

$$D \leftarrow H/\mathrm{max}_{v \in \Omega} H_v$$

**return** $(H, D)$

**end function**

$$m \leftarrow m^{(0)}$$

$$P \leftarrow \mathrm{Forward}(m); \quad (H, D) \leftarrow \mathrm{Backward}(P)$$

**repeat**

$$m \leftarrow m - g_v \chi_v [D - D_v]_+ + g_g \chi_g \left[D_g - D\right]_+$$

$$P \leftarrow \mathrm{Forward}(m); \quad (H, D) \leftarrow \mathrm{Backward}(P)$$

**until** convergence or the iteration limit; keep the prescribed RI history fixed.

**return** $(m, P, H, D)$

The initial RI history was held fixed during the OSMO iterations (Tables S3 and S4). We then converted the optimized dynamic patterns to irradiance and backprojected each frame through the initial RI field corresponding to its delivery time. The resulting three-dimensional fluence-rate fields and their durations drove a second *TVPSim* simulation. Applying Eq. (S20) to the updated conversion fields yielded the refined RI history for the dynamic exposure.

### ***Overprinting***

Both the new VAM geometry and the previously printed LCD component were voxelized on a common Cartesian grid derived from the VAM bounding box. The LCD component was treated as a fixed optical inclusion within homogeneous resin. Its RI, $n_{\mathrm{pre}}$, and the surrounding resin RI remained constant during the calculation. A single angle-dependent projection sequence was optimized and repeated over the overprinting exposure.

The voxelized LCD-component occupancy $M_{\mathrm{pre}}(\mathbf{r})$ was smoothed with a normalized Gaussian kernel $G_\sigma$ to obtain a continuous transition between the two materials. The smoothed occupancy $\alpha$ defined the fixed overprinting RI field $n_{\mathrm{op}}$:

$$
\begin{gathered}
\alpha(\mathbf{r}) = \left(G_\sigma * M_{\mathrm{pre}}\right)(\mathbf{r}), \\
n_{\mathrm{op}}(\mathbf{r}) = [1 - \alpha(\mathbf{r})]n_0 + \alpha(\mathbf{r})n_{\mathrm{pre}}.
\end{gathered}
\tag{S25}
$$

This physical smoothing scale was converted to voxel units separately along each axis using the corresponding voxel pitch, with zero occupancy outside the grid. The original occupancy threshold $M_{\mathrm{pre}} > 0.5$ was retained to identify the existing component for exclusion from curing-dose optimization.

Rays were traced through $n_{\mathrm{op}}$ using the eikonal equation and the same GPU gradient evaluation and midpoint RK2 scheme described above. The continuous RI transition produced ray bending on entry to and exit from the LCD component. Rays continued through its interior and back into the resin, retaining its influence on downstream focusing and light distribution.

Container-entry optics were treated separately. At the outer and inner cylindrical container interfaces, transmitted directions followed Snell’s law, $n_i \sin\vartheta_i = n_t \sin\vartheta_t$, where $n_i, n_t$ are the incident and transmitted RIs and $\vartheta_i, \vartheta_t$ are the angles to the interface normal. Ray power was weighted by the unpolarized Fresnel transmission coefficient $T$:

$$
\begin{gathered}
r_s = \frac{n_i \cos\vartheta_i - n_t \cos\vartheta_t}{n_i \cos\vartheta_i + n_t \cos\vartheta_t}, \quad r_p = \frac{n_t \cos\vartheta_i - n_i \cos\vartheta_t}{n_t \cos\vartheta_i + n_i \cos\vartheta_t}, \\
R = \frac{1}{2}\left(r_s^2 + r_p^2\right), \qquad T = 1 - R.
\end{gathered}
\tag{S26}
$$

Here $r_s$ and $r_p$ are the Fresnel amplitude-reflection coefficients, and $R$ is the unpolarized reflected power fraction. Container-reflected power was treated as a transmission loss. Within the resin and LCD component, eikonal tracing used a single continuous trajectory without Fresnel splitting at the component boundary. The same absorption coefficient $\mu$ was applied to both materials, and Beer–Lambert attenuation was accumulated along the entire path.

The LCD component was excluded from the active resin domain, the target and void masks, and dose normalization and curing-quality metrics. Light transport through it was retained, including diagnostic optical fluence, but no curing-dose constraint or OSMO correction was applied within the previously printed material.

OSMO used the matched forward/backward transport and simultaneous correction in Eqs. (S23) and (S24), with the same thresholds and gains defined above. The RI field and optical configuration remained fixed, and identical static views could be reused by summing their exposure weights. Tables S5 and S6 give the corresponding algorithms.

**Table S5:** Eikonal forward projection for overprinting with a fixed refractive component

**Overprinting eikonal forward projection**

**input:** $m = 0$ outside $\Omega$; fixed $n_{\mathrm{op}}$, angles $\theta_j$, container/projector geometry, and common $\mu, h, N_s$.

**output:** $P = \{P_j\}$.

**for each** projection view $j$ **do**

$$\tilde{P}_j \leftarrow 0$$

**for each** projector ray $(q, a)$ **do**

Apply Snell/Fresnel container entry and initialize $(\mathbf{r}, \mathbf{u}, \omega)$.

**while** the ray is inside the optical domain **do**

$$(\mathbf{r}_m, \mathbf{r}, \hat{\mathbf{s}}) \leftarrow \mathrm{RK2}_h[n_{\mathrm{op}}](\mathbf{r}, \hat{\mathbf{s}})$$

$$c \leftarrow \omega \exp(-\mu h/2) h A_q / (N_s V)$$

$$\tilde{P}_j(q) \leftarrow \tilde{P}_j(q) + c \sum_v b_v(\mathbf{r}_m) m_v; \quad \omega \leftarrow \omega \exp(-\mu h)$$

**end while**

**end for**

$$P_j \leftarrow \left[\tilde{P}_j\right]_+$$

**end for; return** $P$.

**Table S6:** Matched eikonal backward projection and OSMO for overprinting

**Overprinting eikonal backward projection and OSMO**

**input:** $m^{(0)} = 0$ outside $\Omega$; $\chi_v, \chi_g, w_j, E_{\mathrm{ref}}, D_v, D_g, g_v, g_g$; fixed optics as in Table S5.

**output:** $m, P, H, D$.

**function** $\mathrm{Backward}(P)$

$$H \leftarrow 0$$

**for each** view $j$, ray $(q, a)$, and segment $(\mathbf{r}_m, c)$ retraced as in Table S5 **do**

$$H_v \leftarrow H_v + w_j E_{\mathrm{ref}} P_j(q) c\, b_v(\mathbf{r}_m) \quad \text{for all neighboring voxels } v$$

**end for**

$$D \leftarrow H / \mathrm{max}_{v \in \Omega} H_v$$

**return** $(H, D)$

**end function**

$$m \leftarrow m^{(0)}$$

$$P \leftarrow \mathrm{Forward}(m); \quad (H, D) \leftarrow \mathrm{Backward}(P)$$

**repeat**

$$m \leftarrow m - g_v \chi_v [D - D_v]_+ + g_g \chi_g \left[D_g - D\right]_+$$

$$P \leftarrow \mathrm{Forward}(m); \quad (H, D) \leftarrow \mathrm{Backward}(P)$$

**until** convergence or the iteration limit; apply corrections only within $\Omega$.

**return** $(m, P, H, D)$

# Supplementary Note 4: Shadowgraphy image formation from predicted refractive-index fields

Shadowgraphy images were calculated from the three-dimensional RI fields predicted by the photopolymerization model, *TVPSim* (Supplementary Note 1). The purpose of this forward calculation was to compare the predicted curing dynamics with the appearance and temporal evolution of the experimental shadowgraphs. The optical calculation, implemented in *TomoPrint*, traced light through each prescribed RI field using spatially uniform incident illumination. The resulting images visualized the optical response of the prescribed RI histories under uniform illumination.

The RI at the 630 nm imaging wavelength was calculated from the simulated double-bond conversion $X(\boldsymbol{r}, t)$, expressed as a fraction, using the measured calibration:

$$n(\mathbf{r}, t) = -0.0132X(\mathbf{r}, t)^2 + 0.019X(\mathbf{r}, t) + 1.5238. \tag{S27}$$

At each output time $t_k$, the field $n_k(\boldsymbol{r})$ was held fixed during ray propagation. Sample rotation and camera alignment set the viewing direction. Parallel rays were launched at subpixel positions, and the prescribed voxel field was sampled by trilinear interpolation. The physical geometric-optics model is given by Eq. (S22). A normalized midpoint Runge–Kutta (RK2) discretization advances the position and tangent, as follows:

$$\mathbf{r}_{\mathrm{m}} = \mathbf{r}_{\ell} + \frac{h_{\ell}}{2}\hat{\mathbf{s}}_{\ell}, \tag{S28a}$$

$$\hat{\mathbf{s}}_{\mathrm{m}} = \mathrm{normalize}\left[\hat{\mathbf{s}}_{\ell} + \frac{h_{\ell}}{2}\mathbf{f}_{n_k}(\mathbf{r}_{\ell}, \hat{\mathbf{s}}_{\ell})\right], \tag{S28b}$$

$$\mathbf{r}_{\ell+1} = \mathbf{r}_{\ell} + h_{\ell}\hat{\mathbf{s}}_{\mathrm{m}}, \tag{S28c}$$

$$\hat{\mathbf{s}}_{\ell+1} = \mathrm{normalize}\left[\hat{\mathbf{s}}_{\ell} + h_{\ell}\mathbf{f}_{n_k}(\mathbf{r}_{\mathrm{m}}, \hat{\mathbf{s}}_{\mathrm{m}})\right]. \tag{S28d}$$

Here $\mathrm{f_n}$ denotes the tangent derivative of the selected optical model; for physical propagation it is the derivative in Eq. (S22). The step index is l, the geometric arclength increment is $\mathrm{h_l}$, and normalization maintains a unit tangent. The step can be reduced to resolve curvature. The spatially uniform incident level $I_b$ is divided among $N_s$ subpixel rays per source pixel. When absorption is included, each ray weight is attenuated along the path using the imaging-wavelength absorption coefficient $\mu_a$:

$$w_{q,a} = \frac{I_b}{N_s} \exp\left[-\sum_{\ell} \mu_a\left(\mathbf{r}_{\mathrm{m},\ell}, t_k\right) h_\ell\right]. \tag{S29a}$$

The exit rays are mapped to the camera through the ideal paraxial thin-lens formulation:

$$u = L - z_f, \quad v_0 = \frac{fu}{u - f}, \quad v = v_0 + \delta v, \quad A = 1 - \frac{v}{f}, \tag{S29b}$$

$$\boldsymbol{\rho}_s = A\boldsymbol{\rho}_L + v\boldsymbol{\alpha}_e, \qquad \boldsymbol{\rho}_L = \boldsymbol{\rho}_e + (L - z_e)\boldsymbol{\alpha}_e, \tag{S29c}$$

$$\boldsymbol{\rho}_{\mathrm{obj}} = \frac{\boldsymbol{\rho}_s}{A} = \boldsymbol{\rho}_e + (z_{\mathrm{eff}} - z_e)\boldsymbol{\alpha}_e, \qquad z_{\mathrm{eff}} = L + \frac{v}{A}. \tag{S29d}$$

In Eqs. (S29b–d), the lens is at axial position L relative to the rotation center, f is its focal length, and $z_f$ is the reference object plane. The nominal image distance $v_0$ satisfies the thin-lens relation, while δv describes sensor displacement (Figure 1c). At the volume exit, $\rho_e$ and $\alpha_e$ are the transverse position and slope; $\rho_L$ and $\rho_s$ are the lens and sensor intersections. Dividing by the signed magnification A gives the object-space image coordinate and the effective focus plane $z_{\mathrm{eff}}$. Each ray contributes its power to the four neighboring image pixels through bilinear weights.

Ray convergence produces bright caustics, whereas divergence reduces intensity. Changing focus alters the positions and strengths of these features. A disturbance close to the focus plane may generate little contrast, while the same RI variation at another depth remains visible. Consequently, shadowgraph contours depend on gradients, depth and viewing direction and do not directly identify a gel boundary or local conversion.

Figure S4 compares the measured shadowgraphs of the gyroid with images calculated from the initial and refined simulation-derived RI histories. The RI fields in this comparison were prescribed by the photopolymerization simulations, and both sets of simulated images used uniform incident illumination. Direct estimation of an RI field from the measured images, using experimental backgrounds, is described separately in Supplementary Note 5.

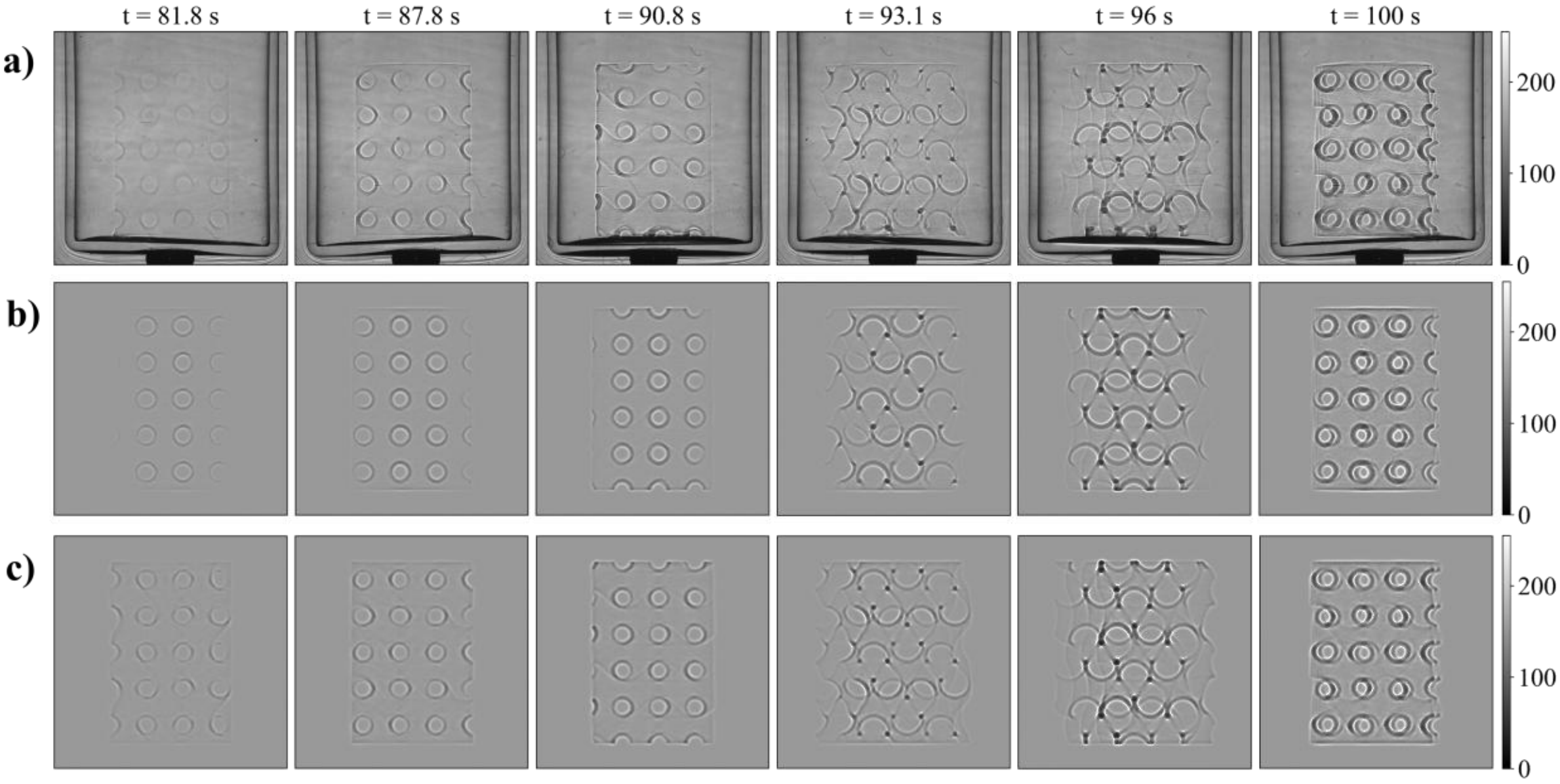

**Figure S4.** Comparison of the experimental shadowgraphs of the gyroid with predictions from initial and refined refractive index histories. a) Experimental shadowgraphs recorded during gyroid curing at the indicated times. b) Simulated shadowgraphs based on the initial RI history predicted under static projections. c) Simulated shadowgraphs based on the refined RI history from a second photopolymerization simulation, using fluence rates calculated by tracing the optimized dynamic projections through the evolving RI field. The simulated images in b) and c) were rendered using uniform incident illumination.

# Supplementary Note 5: Direct refractive-index reconstruction from shadowgraphy

We estimated the evolving three-dimensional RI contrast directly from the recorded shadowgraphs. At each optimization step, a trial RI field was used to predict the camera images. The difference between prediction and measurement was then differentiated through the optical calculation to update the field. The camera images and field representation were downsampled to obtain a representative RI distribution and its temporal evolution at a tractable computational cost.

## *Measured images and background reference*

The first complete vial rotation, corresponding to the first 12 s of the video, supplied 360 background frames. For each later image, a reference background $B_k$ was obtained by cyclic interpolation between the frames corresponding to the same vial angle. This measured reference accounts for illumination nonuniformity and background structure present in the optical setup. The measured reference was included to reduce background-related mismatch, allowing the fitted field to describe the additional changes that develop during curing.

A scalar gain estimated from a clear image patch corrected each measured frame once before fitting, giving the target intensity $I_k$ in units of the full-scale video intensity. The backgrounds and these gain corrections were held fixed throughout the inversion. Thus, the simulated-RI comparison in Supplementary Note 4 used uniform illumination, whereas the direct reconstruction used the measured first-rotation backgrounds.

## *Smooth spatial and temporal representation*

The unknown field was represented by overlapping cubic B-spline functions on a regular three-dimensional control grid. Each coefficient adjusts a smooth local contribution to the field, so the RI variation changes continuously between grid locations. With spatial basis functions $B_v$, coefficients $q_v$ and contrast scale $\alpha$, the dimensionless effective contrast $c$ and normalized field $\eta$ are

$$
\begin{gathered}
c(\boldsymbol{r},t) = \alpha \sum_{v} q_v(t) B_v(\boldsymbol{r}), \quad \eta(\boldsymbol{r},t) = 1 + c(\boldsymbol{r},t), \\
q_v(t) = (1-\xi) q_v^0 + \xi q_v^1, \quad \xi = \frac{t-t_0}{t_1-t_0}.
\end{gathered}
\tag{S30}
$$

The second line of Eq. (S30) describes evolution within a fitted interval: the coefficient fields at its start and end are interpolated linearly in time. Both endpoint fields are fitted jointly. Cubic B-splines provide continuous first and second spatial derivatives. Field values, gradients and Hessians (matrices of second spatial derivatives) were evaluated analytically from the same 64 neighboring coefficients, including the grid-spacing factors. This smooth representation avoids discontinuities in the derivatives used to bend rays and calculate the reconstruction gradient. Coefficients outside the permitted support and in the outer grid layers were fixed to zero, connecting the fitted field to a homogeneous exterior.

### ***Forward prediction of the measured shadowgraphs***

For a trial field, each illumination ray was assigned a fixed weight sampled from $B_k$ at the detector position it would reach in the absence of RI contrast. The background texture was therefore transported with the rays as they were deflected. Let $S_k$ denote the resulting ray image and $S_k(0)$ the image calculated with zero contrast. The predicted camera image $P_k$ was defined by

$$
P_k = B_k + G_k[S_k(q_k) - S_k(0)], \quad G_k = \frac{B_k}{\max(S_k(0), \varepsilon_B)}. \tag{S31}
$$

All operations in Eq. (S31) are pixelwise. The positive floor $\varepsilon_B$ protects the denominator. The reference image $S_k(0)$ and factor $G_k$ are calculated once for each view and held fixed. This formulation reproduces the measured background when the contrast is zero, while changes in the trial field alter the predicted shadowgraph.

To calculate both the images and their derivatives, rays were advanced with a reversible canonical formulation following the adjoint nonlinear ray-tracing approach of Teh et al.[8]. Here, a step first updates the ray velocity from the local field gradient and then advances the position using that updated velocity. With normalized propagation index $\nu$ and canonical velocity $\boldsymbol{v}$, the step and its force Jacobian are

$$
\begin{gathered}
\boldsymbol{v}_{l+1} = \boldsymbol{v}_l + h\boldsymbol{F}(\boldsymbol{r}_l), \quad \boldsymbol{r}_{l+1} = \boldsymbol{r}_l + h\boldsymbol{v}_{l+1}, \\
\boldsymbol{F} = C\boldsymbol{g}, \quad \boldsymbol{J}_F = C\boldsymbol{H} + C'\boldsymbol{g}\boldsymbol{g}^{\mathrm{T}}, \quad \boldsymbol{g} = \nabla\eta, \boldsymbol{H} = \nabla^2\eta.
\end{gathered}
\tag{S32}
$$

Here, $C(\eta) = \nu\frac{d\nu}{d\eta}$, $C' = \frac{dC}{d\eta}$, and h is an increment of the canonical ray parameter. The canonical velocity is not constrained to unit length, unlike the geometric tangent in Eq. (S28). The reconstruction used the fixed reciprocal-index convention $\nu = \eta^{-1}$, giving $C = -\eta^{-3}$, $C' = 3\eta^{-4}$. The reported $c$ is therefore an effective relative RI contrast conditional on this optical model; it was not converted to an absolute material RI through the conversion calibration in Eq. (S27).

Only each ray’s final position, velocity and step count need to be retained for differentiation. The detector mapping $\Pi$ converts the final state to continuous pixel coordinates, and the ray power $\omega_a$ is distributed over the four neighboring pixels using bilinear weights $W_p$. Contributions outside the detector crop are discarded. Table S7 summarizes the forward prediction used in the reconstruction.

**Table S7:** Forward shadowgraph prediction for direct RI reconstruction

**Forward shadowgraph prediction**

**input:** endpoint fields $q^0, q^1$; times and views; measured backgrounds; fixed source, camera and sampling settings.<br>
**output:** predictions $P_k$ and terminal ray records.<br>
**for each** recorded view k **do**

- $\xi_k \leftarrow \frac{t_k - t_0}{t_1 - t_0}$; $q_k \leftarrow (1 - \xi_k)q^0 + \xi_k q^1$.
- Retrieve $B_k$, $S_k(0)$ and $G_k$; clear the raw detector image $S_k$.
- **for each** fixed subpixel launch ray a **do**
  - Set $\boldsymbol{r}$ at the source, $\boldsymbol{v}$ along the incident camera normal, and N $\leftarrow$ 0.
  - Set the ray weight $\omega_a$ from $B_k$ at its undisturbed detector coordinate.
  - If the ray intersects the optical box, advance to its entry with the fixed numerical offset.
  - **while** the ray is inside the optical box and the step budget remains **do**
    - $\eta \leftarrow 1 + \alpha \sum_v q_{kv} B_v(\boldsymbol{r})$, $\boldsymbol{g} \leftarrow \nabla \eta$.
    - $\boldsymbol{v} \leftarrow \boldsymbol{v} + hC(\eta)\boldsymbol{g}$; $\boldsymbol{r} \leftarrow \boldsymbol{r} + h\boldsymbol{v}$; N $\leftarrow$ N + 1.
  - **end while**
  - Reject an evaluation with a step-limit or invalid-state failure; rays missing the box remain unperturbed.
  - Save $(\boldsymbol{r}_N, \boldsymbol{v}_N, N)$; $\boldsymbol{u} \leftarrow \Pi(\boldsymbol{r}_N, \boldsymbol{v}_N)$.
  - $S_{kp} \leftarrow S_{kp} + \omega_a W_p(\boldsymbol{u})$ for the four detector neighbors p.
- **end for**
- Apply detector-area averaging if enabled; $P_k \leftarrow B_k + G_k[S_k - S_k(0)]$.

**end for**; **return** predicted images and terminal ray records.

### *Objective function and adjoint reconstruction*

The field coefficients were adjusted to minimize the disagreement between predicted and measured images. For frame index k, pixel index p and fixed pixel weights $w_p$, the image discrepancy is

$$\mathcal{L}_{\text{data}} = \frac{1}{Z} \sum_{k,p} w_p \left(P_{kp} - I_{kp}\right)^2. \tag{S33}$$

The normalization $Z = N_f \left(\sum_p w_p\right) \sigma^2$ uses the number of fitted frames $N_f$, the sum of pixel weights and a fixed intensity scale $\sigma^2$. The scale sets the relative weight of the image term; it does not represent an independently measured noise variance. A spatial regularization term discourages unnecessary variation between neighboring coefficients. The total objective adds the mean of this penalty over the two endpoint fields:

$$\mathcal{L} = \mathcal{L}_{\text{data}} + \frac{\lambda_s}{2} \sum_{e=0}^{1} \sum_{a \in \{x,y,z\}} \left\langle \left( \frac{D_a q^e}{\Delta a} \right)^2 \right\rangle. \tag{S34}$$

Here $D_a$ is the difference between adjacent coefficients in direction a, $\Delta a$ is their spacing, and angle brackets denote the mean over the corresponding neighbor pairs. The regularization weight $\lambda_s$ controls the balance between image agreement and spatial variation. The penalty acts on the coefficient fields, including their fixed boundary values. No additional temporal-rate penalty was applied; evolution within each interval follows Eq. (S30).

The adjoint computes the derivative of the image mismatch with respect to every spline coefficient by propagating sensitivities backward through the same optical calculation. It first differentiates the background correction, pixel accumulation and detector mapping. For each ray, $\boldsymbol{\lambda} = \frac{\partial \mathcal{L}}{\partial \boldsymbol{r}}$ and $\boldsymbol{\mu} = \frac{\partial \mathcal{L}}{\partial \boldsymbol{v}}$ denote sensitivities to its position and velocity. Starting from their final values, the preceding ray state is recovered algebraically and the sensitivities are updated as

$$
\begin{gathered}
\boldsymbol{\beta}_l = \boldsymbol{\mu}_{l+1} + h\boldsymbol{\lambda}_{l+1}, \quad \boldsymbol{\mu}_l = \boldsymbol{\beta}_l, \\
\boldsymbol{\lambda}_l = \boldsymbol{\lambda}_{l+1} + h{\boldsymbol{J}_F}^{\mathrm{T}}\boldsymbol{\beta}_l.
\end{gathered}
\tag{S35}
$$

At the recovered position, each neighboring spline coefficient receives the contribution

$$
\frac{\partial \mathcal{L}}{\partial q_v} \mathrel{+}= h\alpha[C\boldsymbol{\beta}_l \cdot \nabla B_v + C' B_v \boldsymbol{\beta}_l \cdot \boldsymbol{g}].
\tag{S36}
$$

The contribution from each frame is distributed to the two endpoint fields using the same interpolation weights as in the forward calculation. After adding the spatial-penalty derivatives, a bounded quasi-Newton optimizer (L-BFGS-B) updates the free coefficients. The adjoint differentiates the discrete ray and detector operations for their current visibility, detector assignment and step count. Table S8 summarizes the gradient calculation and repeated field updates.

**Table S8:** Adjoint gradient calculation and RI reconstruction

**Adjoint gradient calculation and RI update**

**input:** $I_k$, fixed background factors and sampling; initial endpoint coefficients and their bounds.<br>
**output:** objective $\mathscr{L}$, endpoint gradients and bounded coefficient estimates.<br>
**repeat** for each optimizer evaluation

- Run Table S7 with the current endpoint coefficients to refresh predictions and terminal records.
- Evaluate Eqs. (S33) and (S34); clear the endpoint gradients.
- **for each** fitted view k **do**
  - Clear the time-specific coefficient gradient $\boldsymbol{g}_{q,k}$.
  - $d_{kp} \leftarrow \frac{2w_p(P_{kp}-I_{kp})G_{kp}}{Z}$. Apply the transpose of detector-area averaging if enabled.
  - **for each** detected ray a **do**
    - $\boldsymbol{b}_a \leftarrow \omega_a \sum_p d_{kp} \nabla_{\boldsymbol{u}} W_p(\boldsymbol{u})$; $(\boldsymbol{\lambda}_N, \boldsymbol{\mu}_N) \leftarrow \left(D_{(\boldsymbol{r},\boldsymbol{v})}\Pi\right)^{\mathrm{T}} \boldsymbol{b}_a$.
    - **for** l = N−1, …, 0 **do**
      - $\boldsymbol{r}_l \leftarrow \boldsymbol{r}_{l+1} - h\boldsymbol{v}_{l+1}$; evaluate $\eta$, $\boldsymbol{g}$, $\boldsymbol{H}$, C and $C'$ at this position.
      - $\boldsymbol{\beta}_l \leftarrow \boldsymbol{\mu}_{l+1} + h\boldsymbol{\lambda}_{l+1}$; scatter Eq. (S36) to the same 64 spline controls.
      - $\boldsymbol{\lambda}_l \leftarrow \boldsymbol{\lambda}_{l+1} + h\boldsymbol{J}_F{}^{\mathrm{T}}\boldsymbol{\beta}_l$; $\boldsymbol{\mu}_l \leftarrow \boldsymbol{\beta}_l$; $\boldsymbol{v}_l \leftarrow \boldsymbol{v}_{l+1} - hC\boldsymbol{g}$.
    - **end for**
  - **end for**
  - Accumulate the frame gradient: $\boldsymbol{g}_q^0 \mathrel{+}= (1-\xi_k)\boldsymbol{g}_{q,k}$; $\boldsymbol{g}_q^1 \mathrel{+}= \xi_k \boldsymbol{g}_{q,k}$.
- **end for**
- Add endpoint spatial-penalty gradients and retain the free coefficients.
- Update the coefficients with L-BFGS-B subject to their prescribed bounds.

**until** a stopping criterion or the iteration budget is reached.<br>
**return** coefficients, sampled fields, predicted images and optimizer status.

### *Gyroid reconstruction at reduced resolution*

The recorded image crop was downsampled to 96 × 114 camera pixels, and the unknown field was described by 57 × 69 × 57 B-spline coefficients in ZYX order. For the vial diameter D = 22 mm, the coefficient spacing was 0.02D = 0.44 mm. These reduced resolutions limited both the number of traced rays and the number of unknown coefficients, making estimation of the dominant gyroid structure and its evolution computationally tractable. The resulting fields were used as representative RI distributions; fine wall thicknesses and weak variations within nominal voids were not treated as independently resolved material measurements.

A cylindrical support restricted the fitted field to the permitted vial region without prescribing the internal gyroid walls or voids. Three outer coefficient layers were fixed to zero. We used $\alpha = 0.003$, $0 \leq q_v \leq 3$, $\lambda_s = 2 \times 10^{-5}$, $\sigma^2 = 0.00435328$ and unit pixel weights. Four subpixel rays were traced per launch pixel with h = 0.01D. The inverse optical model used an effective free-space detector plane at 2D and a source gap of 0.3D; absorption, interface refraction and additional RI smoothing were disabled. These optical settings were held fixed during fitting.

Two 12 s intervals, [78, 90] and [88.6, 100.6] s, supplied the displayed fields. Each fit used 289 training frames; 36 designated holdouts and 36 additional reserved frames were excluded. The two endpoint fields were fitted jointly within each interval, while the intervals were fitted separately. Both fits reached the 60-iteration budget. No simulated RI field or CAD gyroid mask was supplied to the inverse problem. A requested time was evaluated within its containing interval, selecting the nearer interval center in the overlap, without extrapolation or blending between fits. Figure S5 combines the measured backgrounds and shadowgraphs with the predicted images, residuals and reconstructed effective RI sections.

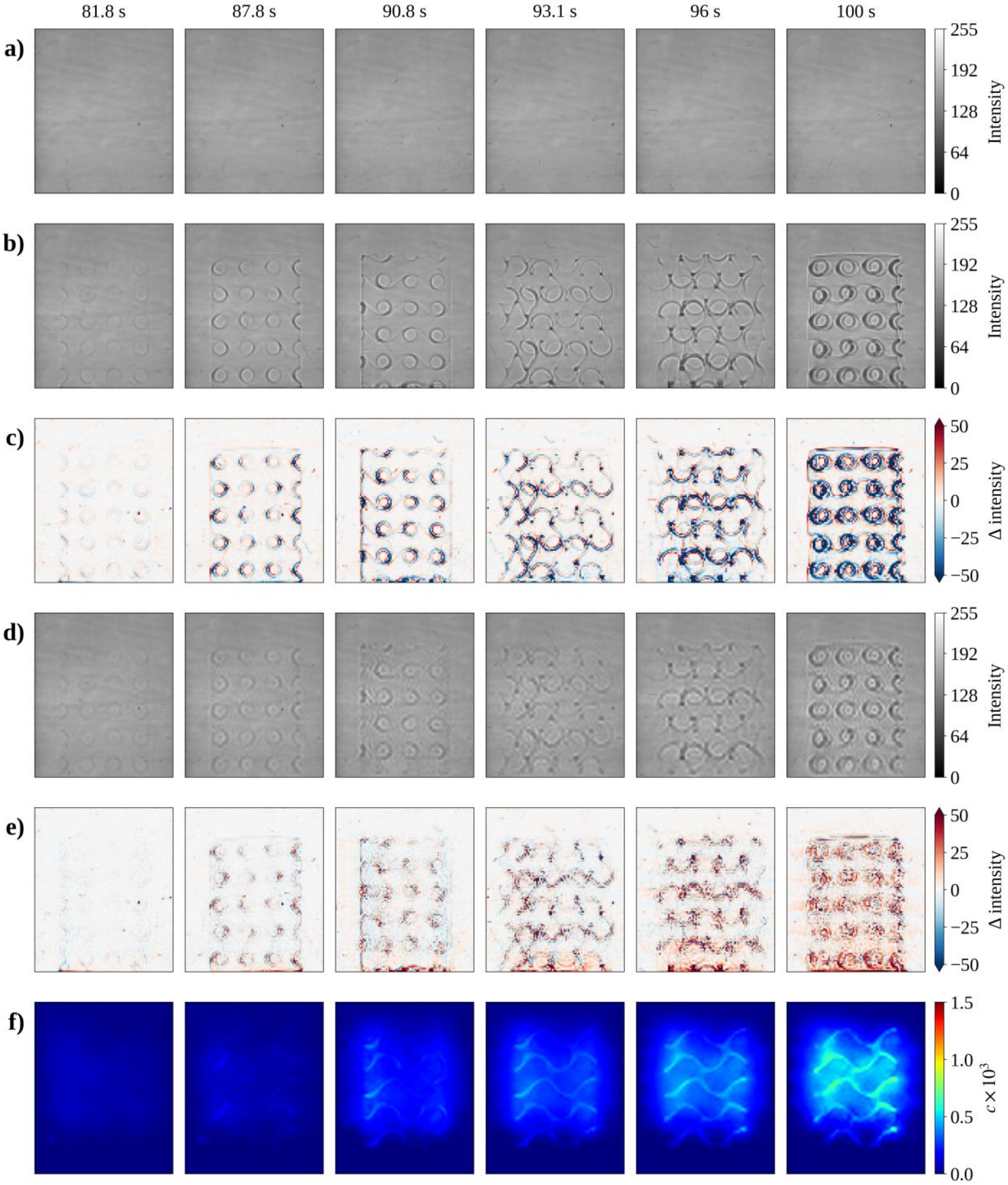

**Figure S5.** Direct RI reconstruction from experimental shadowgraphy. Rows show a) angle-matched background B from the first vial rotation, b) gain-corrected measured intensity I, c) measured change $I - B$, d) predicted intensity P, e) residual $P - I$, and f) reconstructed effective RI contrast $c \times 10^3$. Columns correspond to the times indicated. Intensities share a 0–255 scale; the two signed rows share limits of −50 to +50, with pointed ends indicating values beyond that range. Row f shows an XY section with y upward.

# Supplementary Note 6: Optical Setups for TVAM Printing and SOVAM Overprinting

Two custom optical platforms were used in this study (Figure S6). We used a 4K projection platform with an index-matching bath for direct TVAM printing and simulation-validation experiments. We used a separate 1080p projection platform for SOVAM overprinting.

## *TVAM platform for direct printing and simulation validation*

This platform comprised a 4K DLP projector (TVP07, Xiamen Zhisen, China), a motorized rotational stage, an index-matching bath, and a shadowgraphy system. The projector provided a projected field of 32.4 × 57.6 mm at the printing plane, corresponding to a nominal pixel pitch of 15 µm. The projector supported independently controlled illumination at 460 and 385 nm. In this study, the 460 nm light engine was used for the TVAM printing experiments.

During printing, the resin-filled vial was suspended from the rotational stage within the index-matching bath. The bath contained the same corresponding resin formulation without photoinitiator. Each rotation comprised 360 projection frames displayed at 30 frames $s^{-1}$ (1° per frame), corresponding to a rotation period of 12 s (5 rpm). Polymerization was monitored with a shadowgraphy system. The vial was illuminated with collimated red light at 630 nm, outside the absorption band of the photoinitiator, from a telecentric light source (PX42-60-5W-R, ES, China), and the transmitted light was imaged onto a CMOS camera (GS3-U3-51S5M-C, FLIR Grasshopper). The imaging axis was perpendicular to the projection axis.

## *TVAM platform for SOVAM overprinting*

SOVAM overprinting was performed using a separate platform equipped with a 1080p DLP projector (TVP07, Xiamen Zhisen, China) and a rotation stage with a 65 mm diameter platform (PRMTZ8/M, Thorlabs). The projected field measured 32.4 × 57.6 mm at the printing plane, corresponding to a nominal pixel pitch of 30 µm. The projector supported illumination at 460 and 365 nm, and the optimized tomographic patterns were projected at 460 nm.

The vial containing the photoresin with/without LCD-printed parts was placed on the rotational stage. Each complete rotation comprised 720 projection frames displayed at 60 frames $s^{-1}$, corresponding to a rotation period of 12 s and a rotational speed of 5 rpm. In this setup, printing was monitored using a monochrome camera (Alvium 1800 U-811m, Allied Vision) positioned to observe the printing region.

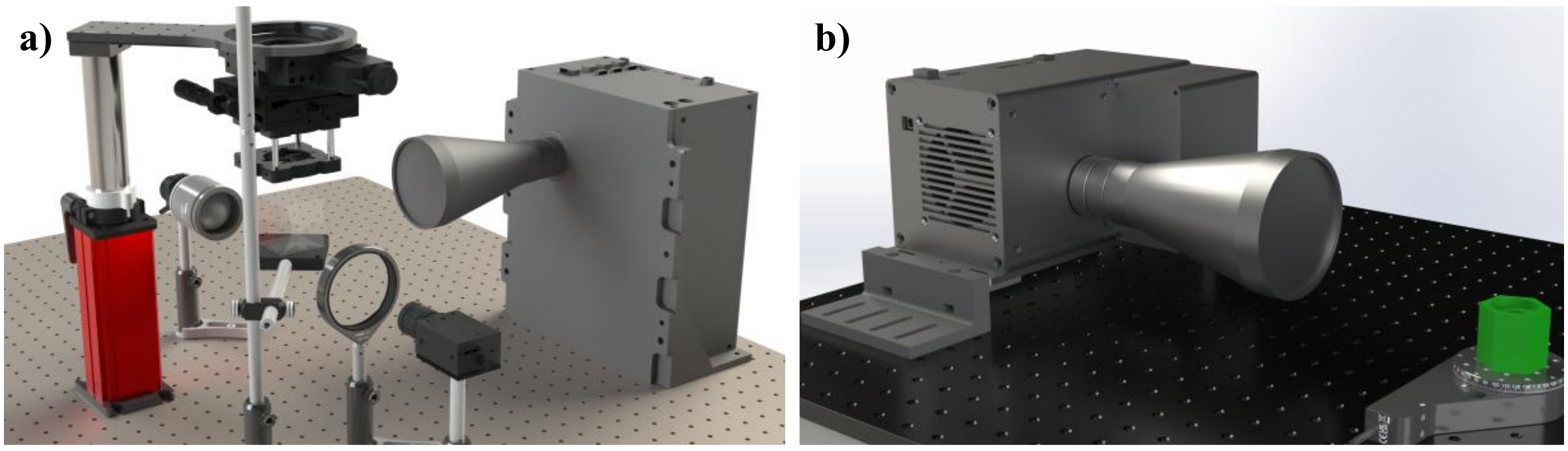

**Figure S6.** Optical setups used for TVAM printing and SOVAM overprinting. a) The 4K platform incorporating an index-matching bath and in situ shadowgraphy. b) The 1080p platform used for SOVAM overprinting.

# Supplementary Note 7: Projector irradiance characterization

Irradiance was measured at 460 nm as a function of projector intensity setting for the 1080p and 4K TVAM platforms (Figure S7a). At the 100% setting, the measured irradiances were 42.2 and 65.54 $mW/cm^2$, respectively. The grayscale response of the 4K projector was also measured at fixed intensity settings of 50%, 70%, 75%, 80%, and 100% (Figure S7b). The measured grayscale–irradiance relationship was used in the simulations to account for the varying grayscale values in the optimized projection patterns.

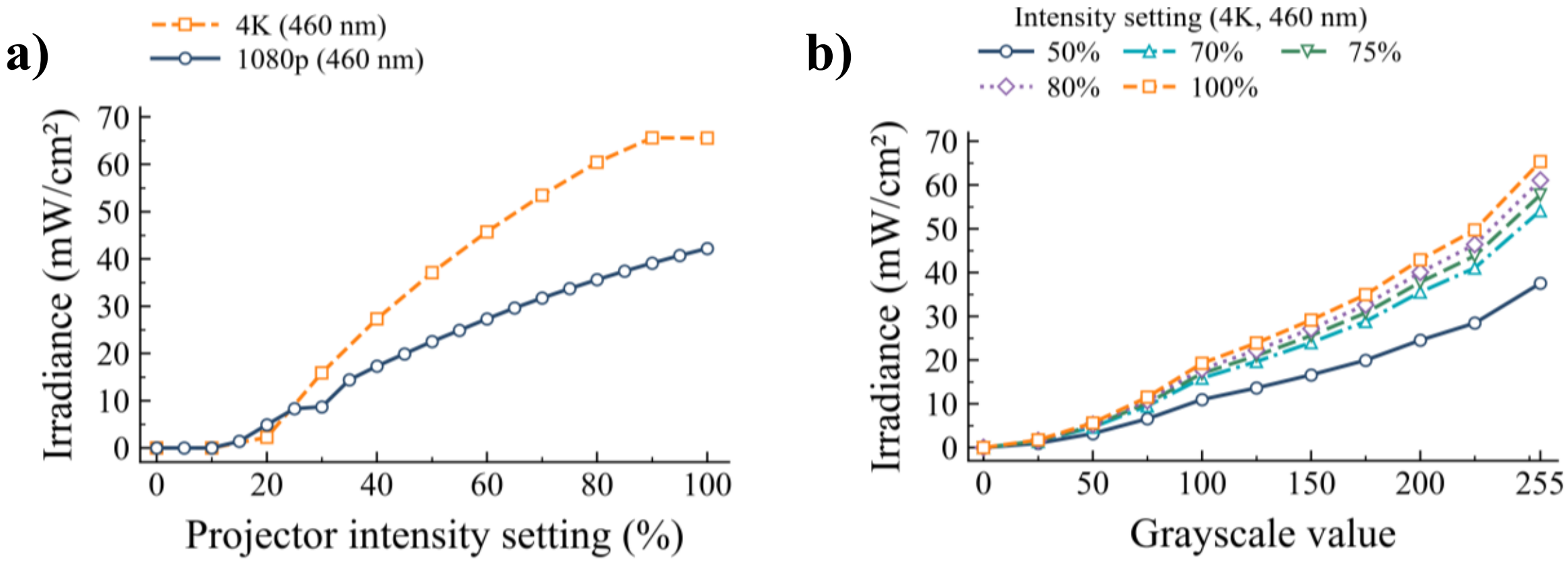

**Figure S7.** Irradiance characterization of the TVAM projectors at 460 nm. a) Irradiance as a function of projector intensity setting for the 1080p and 4K platforms. b) Irradiance as a function of grayscale value for the 4K projector at fixed intensity settings of 50%, 70%, 75%, 80%, and 100%.

# Supplementary Note 8: Experimental assessment of printing performance

We assessed printing performance using test structures with negative features of decreasing dimensions and a stepped-pyramid specimen. The feature benchmarks were used to evaluate whether the intended openings remained open after washing and post-processing. The stepped pyramid was used to evaluate dimensional accuracy during direct TVAM printing on the 1080p platform.

## *Experimental assessment of negative features*

A solid cylinder with a diameter of 14 mm and a height of 4 mm contained a parameterized array of negative features with diameters decreasing from 4 mm to 150 µm (Figure S8a). This geometry was printed independently using the layerwise printer and the TVAM setup to evaluate negative-feature formation in each printing method. We examined the printed parts after washing and post-processing to identify which nominal features were successfully generated and preserved. Figure S8 shows representative negative-feature benchmarks fabricated by LCD printing and TVAM.

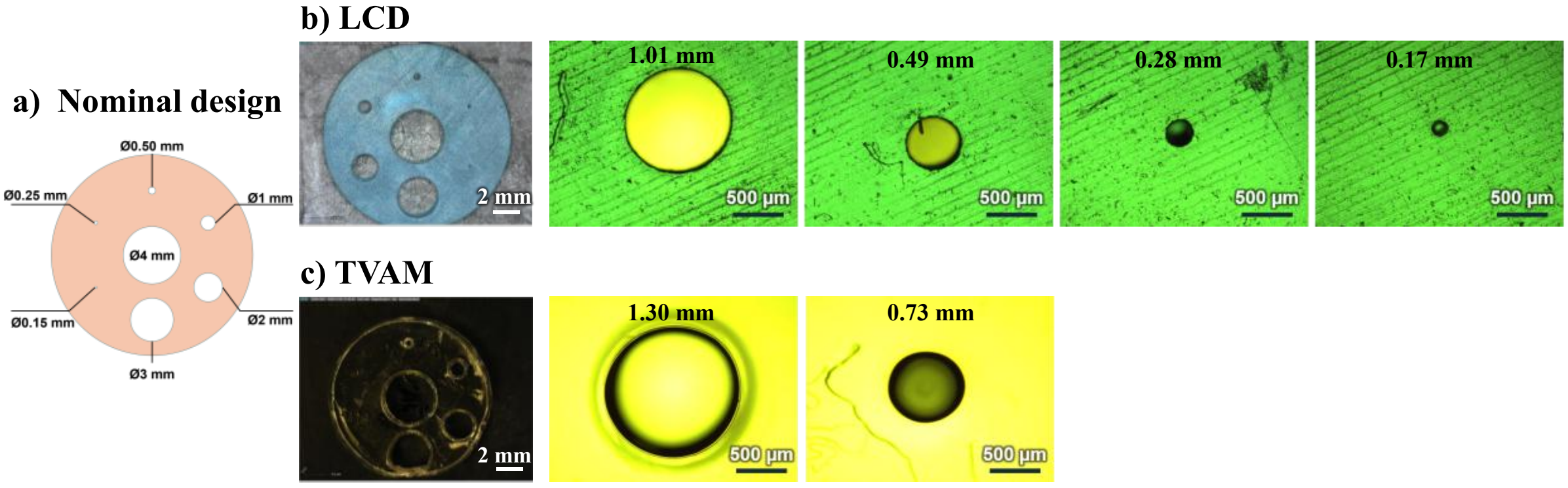

**Figure S8.** Negative-feature benchmarks fabricated by LCD printing and direct TVAM. a) Nominal design of the cylindrical specimen. b) LCD-printed specimen and microscopy images of selected pores. (c) TVAM-printed specimen and microscopy images of selected openings. Measured pore diameters are annotated in the microscopy images.

### ***Dimensional assessment of direct printing on the 1080p platform***

A stepped pyramid was printed using the 1080p platform without an external index-matching bath or an LCD template. Diameters were measured at six levels and compared with the corresponding nominal dimensions. Figure S9 presents the measurements as mean ± standard deviation.

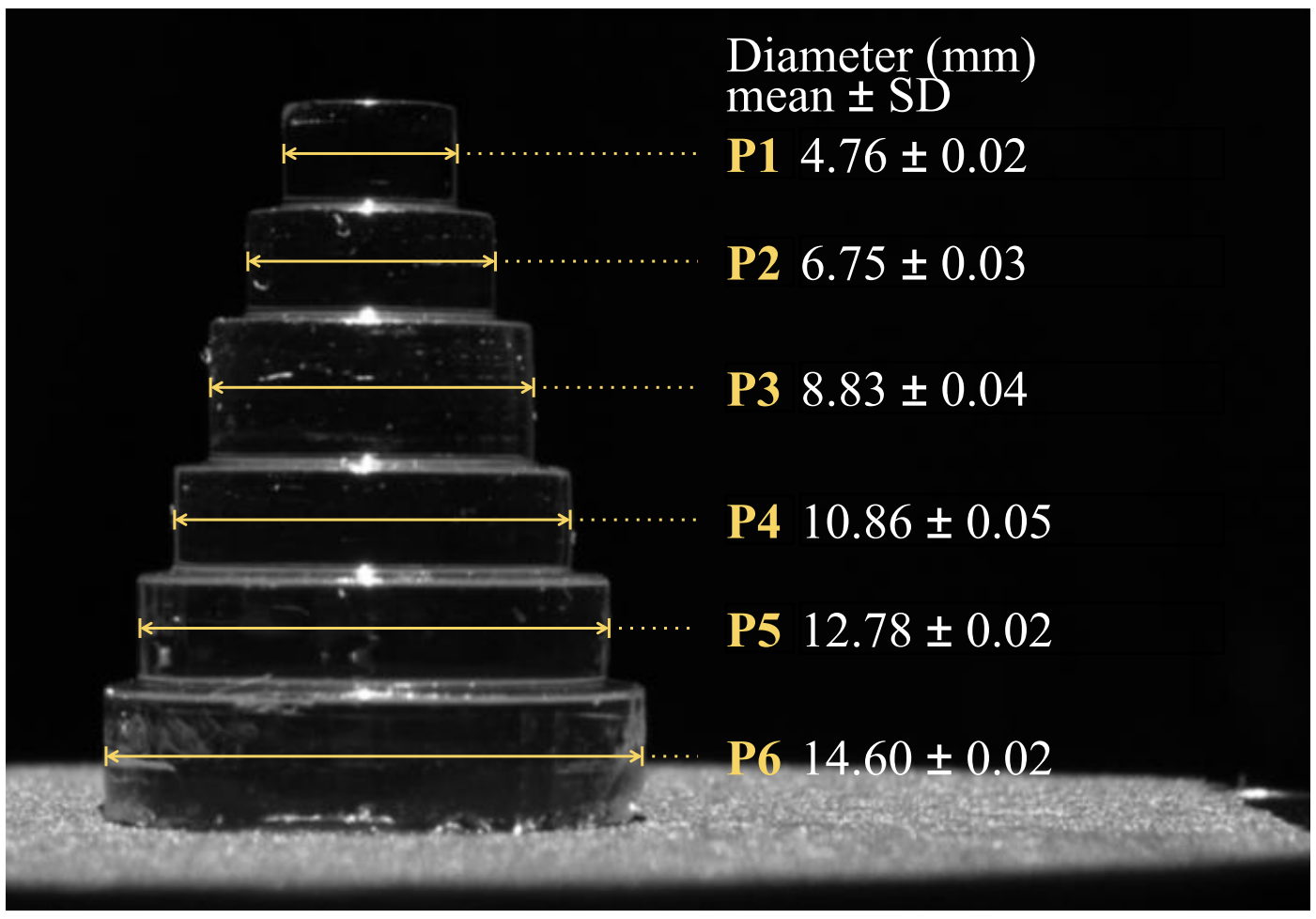

**Figure S9.** Diameter measurements of a stepped pyramid printed using the direct 1080p TVAM configuration. Arrows identify the six measurement levels, from P1 at the top to P6 at the base. The corresponding nominal diameters were 5, 7, 9, 11, 13, and 15 mm.

# Supplementary Note 9: Printing parameters

Tables S9–S11 list the intensity setting and printing time for direct TVAM with an index-matching bath (4K platform), direct TVAM without an index-matching bath (1080p platform), and SOVAM (1080p platform). Intensity settings are given relative to the irradiance at the print plane at 100%: 65.5 mW $cm^{-2}$ for the 4K platform and 42.2 mW $cm^{-2}$ for the 1080p platform. One rotation comprised 360 frames displayed at 30 frames $s^{-1}$ on the 4K platform (1° per frame) and 720 frames at 60 frames $s^{-1}$ on the 1080p platform (0.5° per frame), giving 12 s per rotation (5 rpm) on both.

**Table S9.** Printing parameters for direct TVAM with an index-matching bath (4K platform).

| Structure | Intensity setting (%) | Printing time (s) |
| --- | --- | --- |
| David | 70 | 48 |
| Thinker | 80 | 36 |
| Ear | 75 | 36 |
| Gyroid | 100 | 96 |
| Francis | 70 | 48 |

**Table S10.** Printing parameters for direct TVAM without an index-matching bath (1080p platform).

| Structure | Intensity setting (%) | Printing time (s) |
| --- | --- | --- |
| David | 100 | 60 |
| C tower | 90 | 36 |
| Res part | 90 | 36 |
| Schwarz, 150 µm | 100 | 48 |
| ELV, unsupported | 80 | 36 |

**Table S11.** Printing parameters for SOVAM (1080p platform, no index-matching bath).

| Structure | Intensity setting (%) | Printing time (s) |
| --- | --- | --- |
| David with brain-shaped template | 87 | 48 |
| Schwarz, 150 µm template wall | 60 | 48 |
| Schwarz, 250 µm template wall | 60 | 48 |
| Hollow pillar, 0.5 mm | 65 | 24 |
| Hollow pillar, 0.75 mm | 70 | 24 |
| Hollow pillar, 1.0 mm | 75 | 24 |
| Hollow pillar, 1.5 mm | 75 | 24 |
| Helix | 65 | 24 |
| Surface-textured cylinder | 60 | 24 |
| ELV, support-assisted | 85 | 36 |

# Supplementary Note 10: Nominal CAD Dimensions

Five application-specific geometry classes and one complex free-form benchmark were used to evaluate the integrated LCD–TVAM overprinting workflow. Their nominal dimensions and intended functions are summarized below and illustrated in Figure S10.

- ***Brain Design:*** A complex brain geometry was selected, positioned, and oriented to fit within the David shape target volume (Figure S10a). It was used to evaluate the reproduction of a complex LCD-defined geometry as an internal negative feature.

- ***Schwarz Architectures:*** Schwarz lattice structures were enclosed within a cylindrical volume with a diameter of 10 mm and a height of 13 mm (Figure S10b). The nominal template wall thicknesses were 150 and 250 µm, and the cubic unit cell had an edge length of 5 mm. These structures were used to evaluate the formation of thin negative features following TVAM overprinting and template dissolution.

- ***Three-dimensional channels:*** Helical sacrificial templates had circular cross-sectional diameter of 1.0 mm, a pitch of 5 mm, and an overall height of 15 mm (Figure S10c). After overprinting with the LV formulation and template dissolution, the templates produced enclosed helical channels within the TVAM-printed volume. These structures served as fabrication benchmarks to demonstrate the potential application of the process to 3D microfluidic architectures.

- ***Hollow pillars and low-Viscosity Support Columns:*** The cylindrical pillars had nominal diameters of 0.5, 0.75, 1.0, and 1.5 mm and heights of 8–11 mm (Figure S10d). Shorter heights were assigned to smaller-diameter columns to reduce buckling during the LCD-printing step. The columns were also tested and used as support structures during TVAM printing with the ELV formulations. In the LV experiments, the columns were used as sacrificial cores and were dissolved after overprinting to generate hollow pillars within the printed matrix. The ELV formulation was used to evaluate whether the columns could prevent sedimentation during printing and simplify post-processing by allowing the soft part to be handled without holding it directly.

- ***Surface Modification Channels:*** The cylindrical substrate had an outer diameter of 11.5 mm, a height of 10 mm, and patterned surface channels with widths of 200, 250, and 350 µm (Figure S10e). The 200 and 250 µm wide channels were 250 µm deep, while the 350 µm wide channels were 400 µm deep.

**a)**

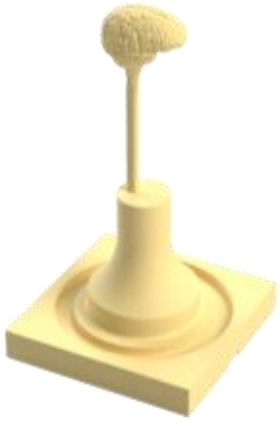

Complex free-form geometry

**b)**

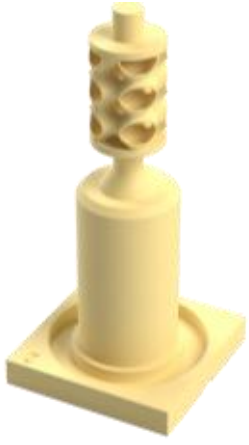

**Envelope:** Ø 10 mm × 13 mm
**Unit cell:** 5 mm; wall thickness: 150–250 µm

**c)**

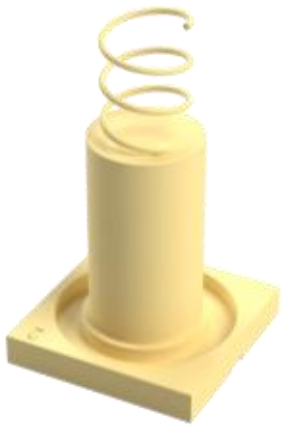

**Channel diameter:** 1.0 mm
**Pitch:** 5 mm; height: 15 mm

**d)**

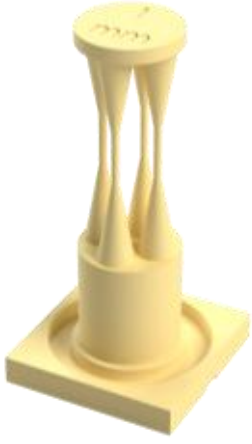

**Pillar diameter:** 0.5–1.5 mm
**Height:** 8–11 mm

**e)**

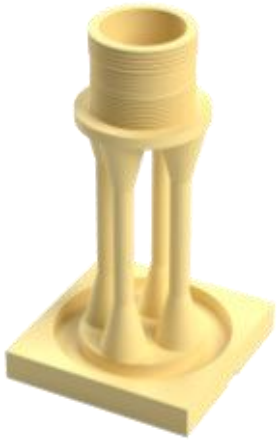

**Channels:** 200–350 µm wide

**Figure S10.** Nominal CAD geometries used for printing benchmarks and the integrated LCD–TVAM overprinting workflow. a) complex free-form brain template, b) cylindrical Schwarz lattice template, c) helical sacrificial template for internal-channel fabrication, d) columns used for support-assisted printing and hollow-pillar fabrication, and e) surface-modification substrate containing patterned channels. Selected nominal dimensions are indicated beside the corresponding CAD renders.

# Supplementary Note 11: Photoresin formulations and preparation

Three photoresin formulations were used in the experiments. The high-viscosity (HV) resin was prepared by mixing PEGDA ($M_n$ = 250 g $mol^{-1}$) and BPAGDA at a mass ratio of 1:2. The low-viscosity (LV) resin contained TEGDMA and Bis-GMA at a mass ratio of 1:1.

An extra-low-viscosity formulation (ELV) was prepared using PEGDA ($M_n$ = 700 g $mol^{-1}$) and DI water at a mass ratio of 1:1. This formulation was used to evaluate how LCD-printed supports facilitate the removal and handling of soft TVAM-printed specimens.

Camphorquinone (CQ, 0.10 wt%) and ethyl 4-(dimethylamino)benzoate (EDAB, 0.20 wt%), calculated relative to the final formulation mass, were used as the photoinitiator and co-initiator, respectively. The compositions of all three formulations are provided in Table S12.

***Resin compatibility with template removal.*** The first overprinting trials used the high-viscosity (HV) formulation. During template dissolution in 5 wt% NaOH at 60 °C, the template swelled before dissolving, so dissolution advanced from the exposed ends of each column inward, and the cured HV matrix also absorbed water and expanded. In hollow-column specimens, the channels left by the dissolved columns were therefore wider at the ends than at mid-height: the channel in Figure S11b measured 3.60 mm at the end and 2.86 mm at mid-height, about twice the nominal diameter of 1.5 mm. The LV formulation remained visibly intact under the same conditions, and 1.5 mm columns gave channels of 1.65 mm (Figure 4c), so LV was used for all further overprinting.

**Table S12. Composition of the HV, LV, and ELV photoresins used in the printing experiments.**

| Component | CAS no. | HV (wt%) | LV (wt%) | ELV (wt%) |
|---|---|---|---|---|
| Poly(ethylene glycol) diacrylate, average ($M_n = 250$) g $mol^{-1}$ (PEGDA250) | 26570-48-9 | 33.23 | — | — |
| Bisphenol A glycerolate diacrylate (BPAGDA) | 4687-94-9 | 66.47 | — | — |
| Bisphenol A glycerolate dimethacrylate (Bis-GMA) | 1565-94-2 | — | 49.85 | — |
| Triethylene glycol dimethacrylate (TEGDMA) | 109-16-0 | — | 49.85 | — |
| Poly(ethylene glycol) diacrylate, average ($M_n = 700$) g $mol^{-1}$ (PEGDA700) | 26570-48-9 | — | — | 49.85 |
| DI Water | — | — | — | 49.85 |
| Camphorquinone (CQ) | 10373-78-1 | 0.10 | 0.10 | 0.10 |
| Ethyl 4-(dimethylamino)benzoate (EDAB) | 10287-53-3 | 0.20 | 0.20 | 0.20 |
| **Total** | — | **100.00** | **100.00** | **100.00** |

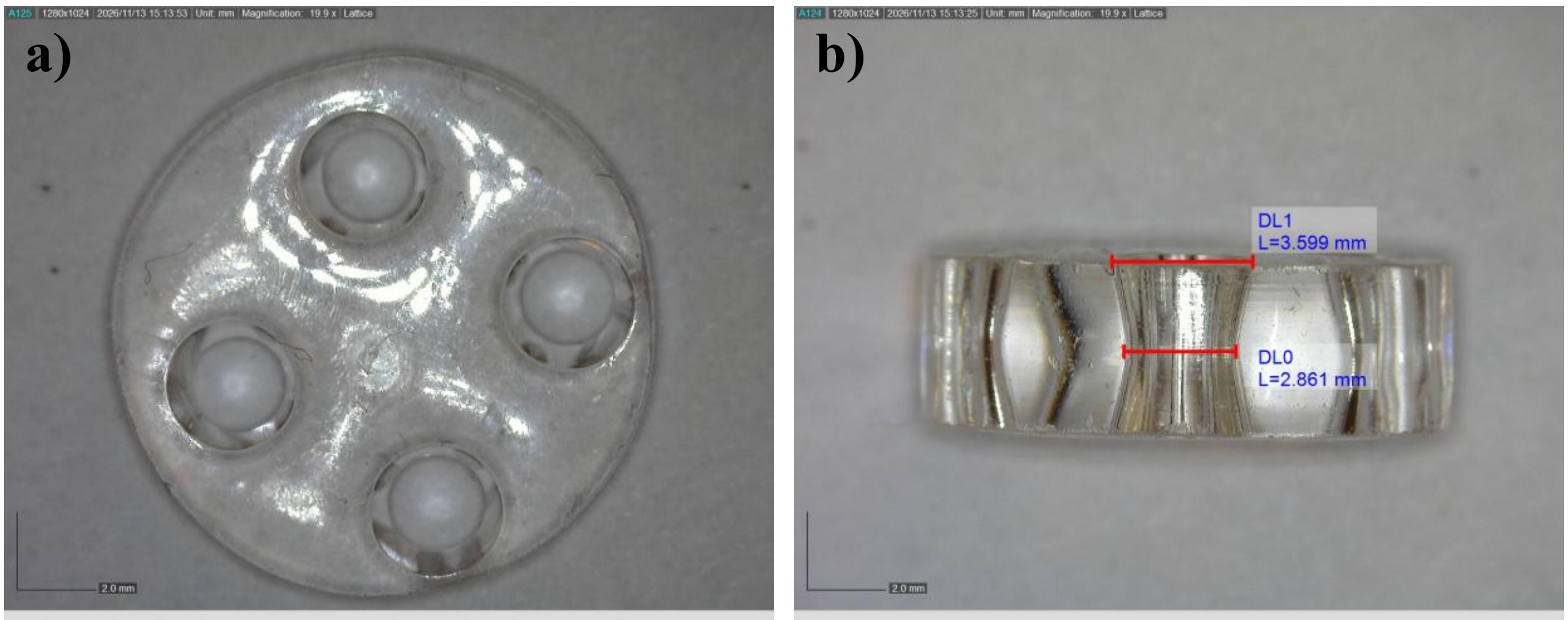

**Figure S11.** HV matrix after template dissolution. a) Top view of a cylindrical specimen with four channels left by dissolved columns. b) Side view of the same specimen. Scale bars, 2 mm.

# Supplementary Note 12: Support assisted TVAM printing with an extra low viscosity resin

We evaluated LCD-printed structures as supports for TVAM printing with the ELV formulation. We printed both supported and unsupported specimens using the same STL file and projection-optimization procedure (Figure S12). Sedimentation was not clearly detectable during printing. After removal, the unsupported specimen was too soft to retain its form. The LCD structure allowed the soft TVAM specimen to be removed and handled indirectly. This comparison highlights the role of LCD structures in facilitating the removal and handling of soft TVAM-printed specimens.

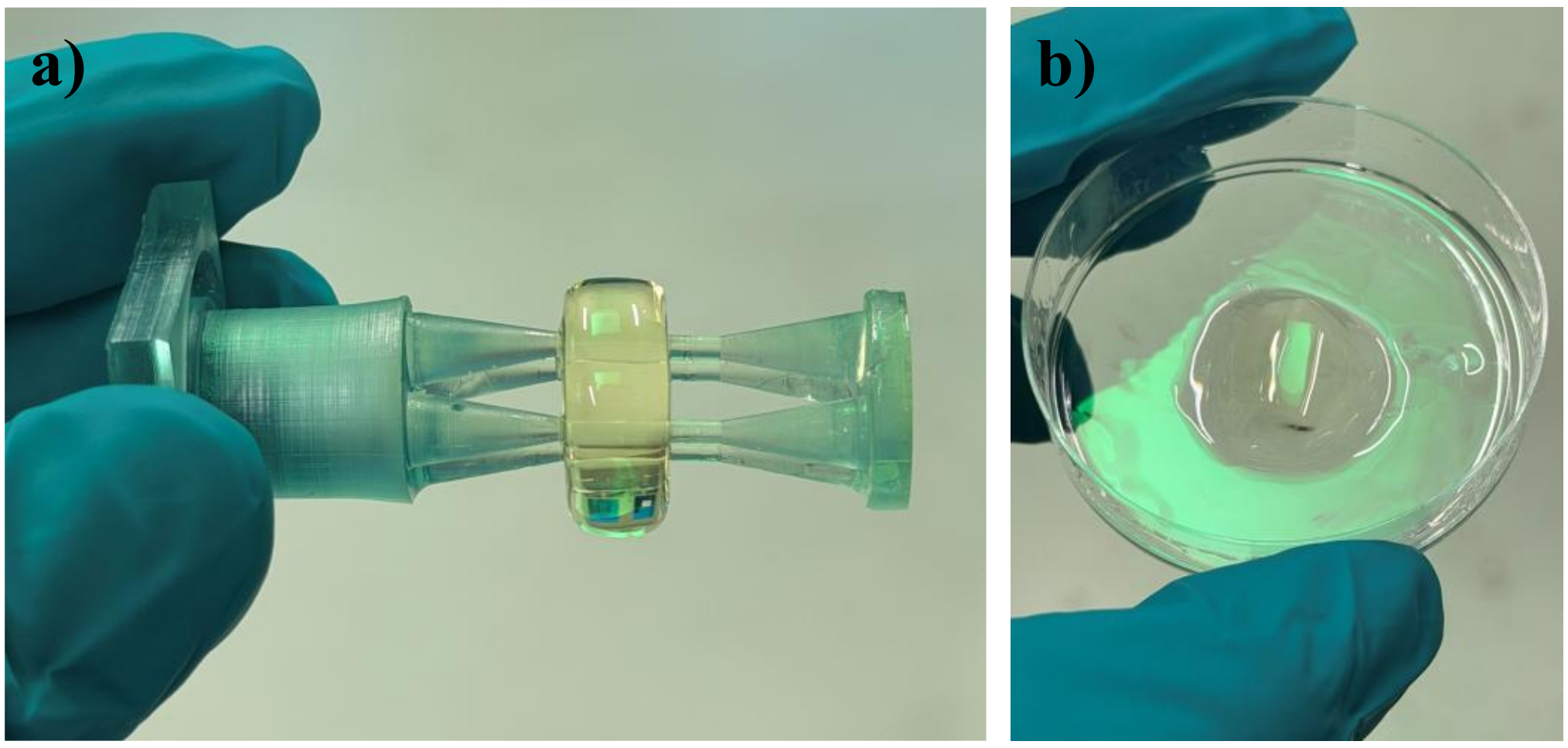

**Figure S12.** Support-assisted and unsupported TVAM printing with the ELV resin. a) Printed specimen attached to an LCD-printed dissolvable column 1.5 mm in diameter. b) Specimen printed without support, shown in a Petri dish after removal from the printing vial.

# Supplementary Note 13: Retained positive features and multimaterial overprinting

In addition to the sacrificial-template configuration used to generate negative features, the integrated LCD–TVAM workflow was evaluated in a retained-feature configuration (Figure S13). The LCD-printed component was fabricated and post-processed as described previously, positioned within the TVAM vial, and later overprinted with the LV photoresin. In this configuration, the alkaline dissolution step was skipped. Consequently, the LCD-defined geometry remained in the final structure as a positive feature, while the TVAM-printed material formed the surrounding and connecting regions.

Sequential multimaterial volumetric printing has previously been demonstrated by replacing the uncured resin around a supported first print before a second volumetric exposure [9,10] . Here, the resulting two-material specimen demonstrates that the integrated workflow is not restricted to the formation of voids, channels, or other negative features. Preformed LCD-defined geometries can instead be retained within a TVAM-printed structure, providing spatially distinct material regions. The integrated LCD–TVAM workflow can therefore be implemented in two complementary configurations: a sacrificial-template for transferring LCD geometries into negative features and a retained-feature configuration for incorporating positive multimaterial elements. The specimen was fabricated using the same dissolvable LCD resin that we have used in the sacrificial-template experiments and serves as a geometric proof of concept.

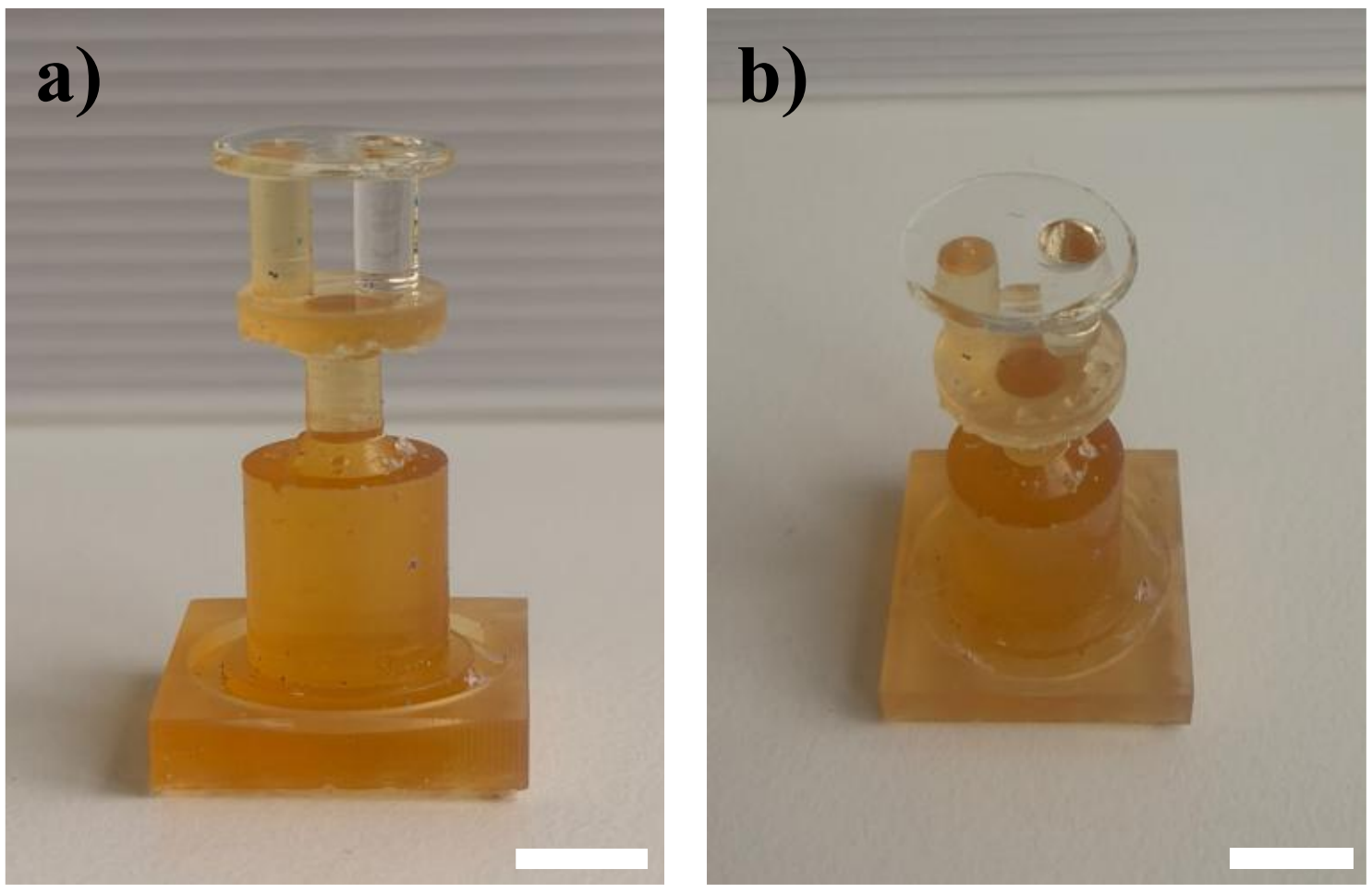

**Figure S13.** Retained LCD-defined positive features in a multimaterial LCD–TVAM assembly. a) Frontal and b) top views of the fabricated two-material specimen. The yellow component was fabricated by LCD printing and intentionally retained during subsequent TVAM overprinting, whereas the transparent regions correspond to the LV photoresin. Scale bars, 10 mm.

## Supplementary Note 14: Template wall thickness

The wall thickness of the Schwarz templates was measured on LCD-printed templates before overprinting (Figure S14). Templates with 150 and 250 µm nominal wall thickness were fractured manually at random locations, and the exposed cross-sections were imaged with a Dino-Lite Premier AM4113T digital microscope calibrated in DinoCapture V2.0. The thickness was measured perpendicular to the template wall, only in regions where the wall was viewed edge-on with both edges sharp and in focus (12 of 19 measurements for the 150 µm design and 9 of 14 for the 250 µm design). The templates measured 161 ± 15 µm and 270 ± 5 µm (mean ± SD), 7.3% and 7.8% above nominal. The relative excess was nearly the same for both designs and similar to the oversizing of the hollow pillars (6–13%, Figure 4c), consistent with the oversizing originating in the LCD-printed template.

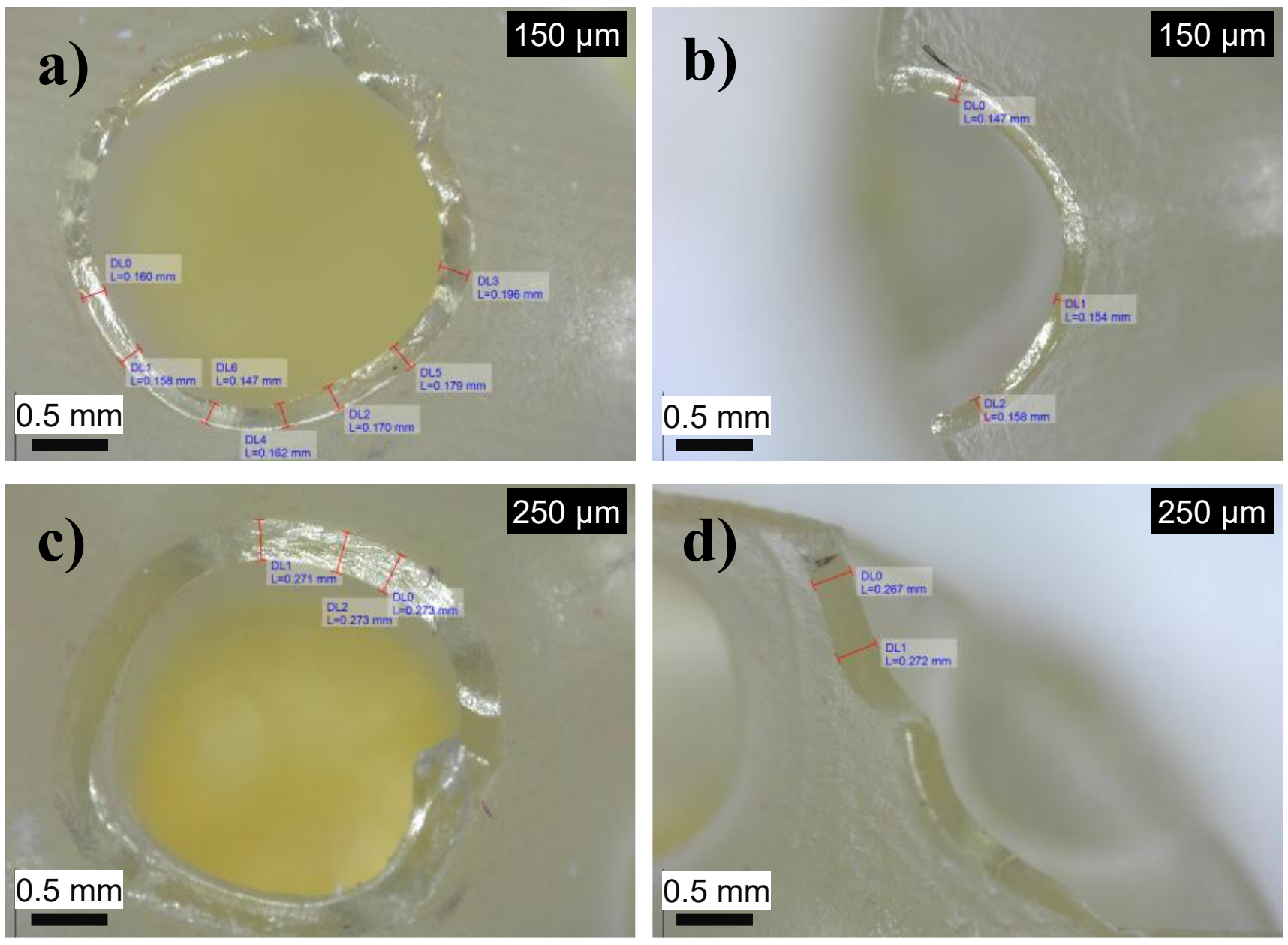

**Figure S14.** Wall thickness of the Schwarz lattice templates. Fracture surfaces of LCD-printed templates with a,b) 150 µm and c,d) 250 µm nominal wall thickness, imaged before overprinting. Red lines and labels mark individual measurements (in mm). Scale bars, 0.5 mm.

# Supplementary Note 15: Imprinted channel dimensions

Rib and channel widths were measured on digital micrographs acquired normal to the patterned TVAM surface using a Dino-Lite AM4113T microscope, as described in Supplementary Note 14 (Figure S15b). In regions I, II, and III, the template ribs defined imprinted channels with nominal widths of 350, 250, and 200 µm and nominal depths of 400, 250, and 250 µm, respectively. The corresponding template channel widths were 250, 250, and 200 µm, with 500 µm channels separating adjacent regions (Figure S15a). Across nine measurements of nominally 250 µm features, the pooled mean width was 250 µm (range 226–263 µm). Three measurements across two nominally 500 µm gaps gave widths of 475, 492, and 504 µm, with a pooled mean of 490.3 µm. In region III, the printed ribs measured 190 ± 7 µm and the channels measured 219 ± 15 µm, compared with a nominal width of 200 µm for each. The sum of the mean rib and channel widths was approximately 409 µm, 2.3% above the nominal 400 µm period.

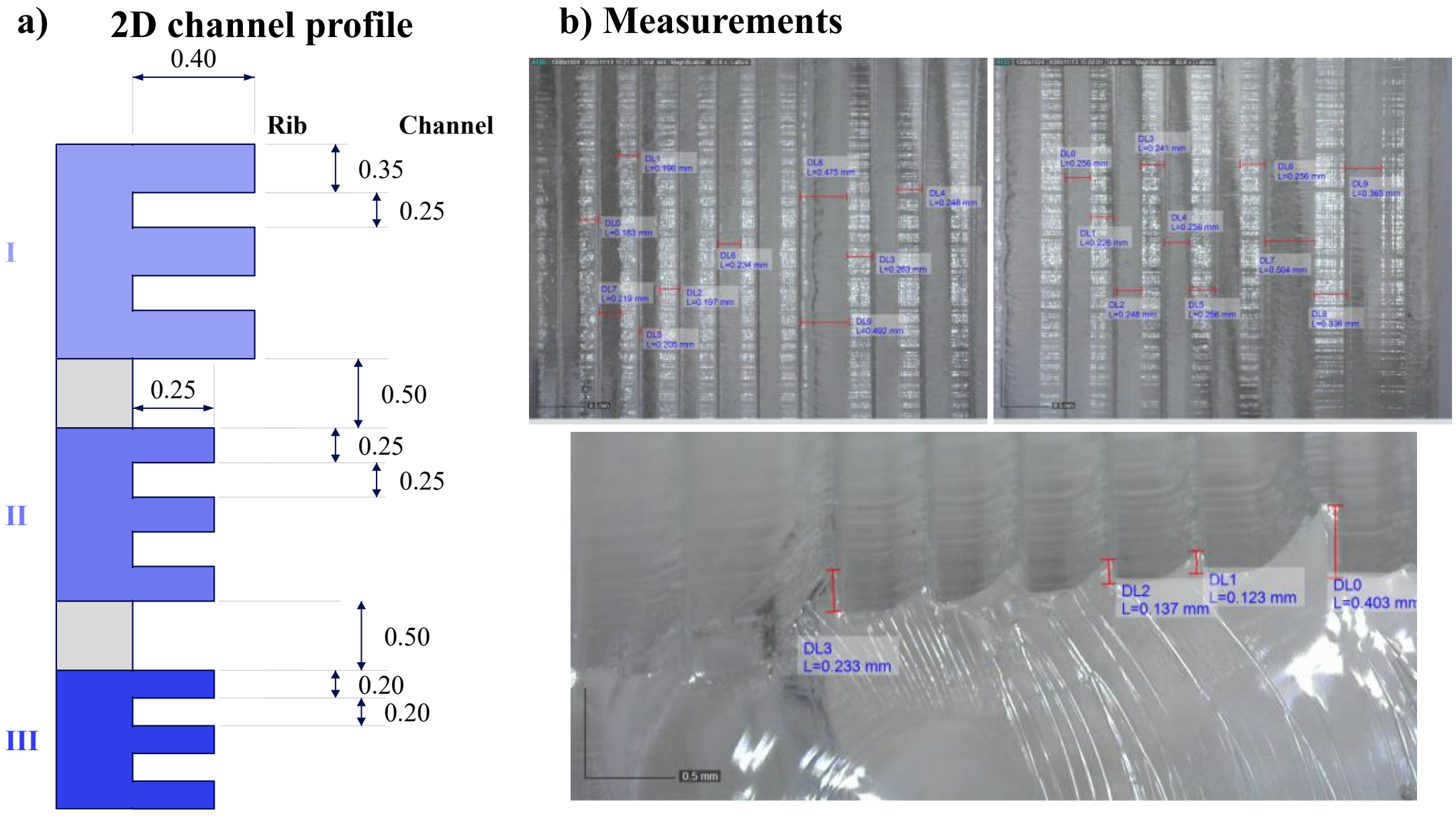

**Figure S15.** Rib and channel dimensions of the cylindrical test structure. a) Two-dimensional template profile showing nominal channel depths of 0.40 mm in region I and 0.25 mm in regions II and III. Shaded regions indicate solid material, and white gaps indicate channels. b) Digital micrographs of the printed surface (top row) and an oblique edge view (bottom). Dimensions are in mm. Scale bars, 0.5 mm.

# Supplementary Note 16: Effect of template compensation

To test the effect of refraction at the template, the David overprint (Figure 4a) was repeated with projections optimized for a homogeneous resin, ignoring the template. All other conditions were unchanged. Without compensation, the part lost the hair curls and facial features, the top of the head printed as a smooth rounded dome, and the neck and shoulders were distorted (Figure S16). With projections computed by ray tracing through the template, as described above, the external David shape was retained (Figure 4a).

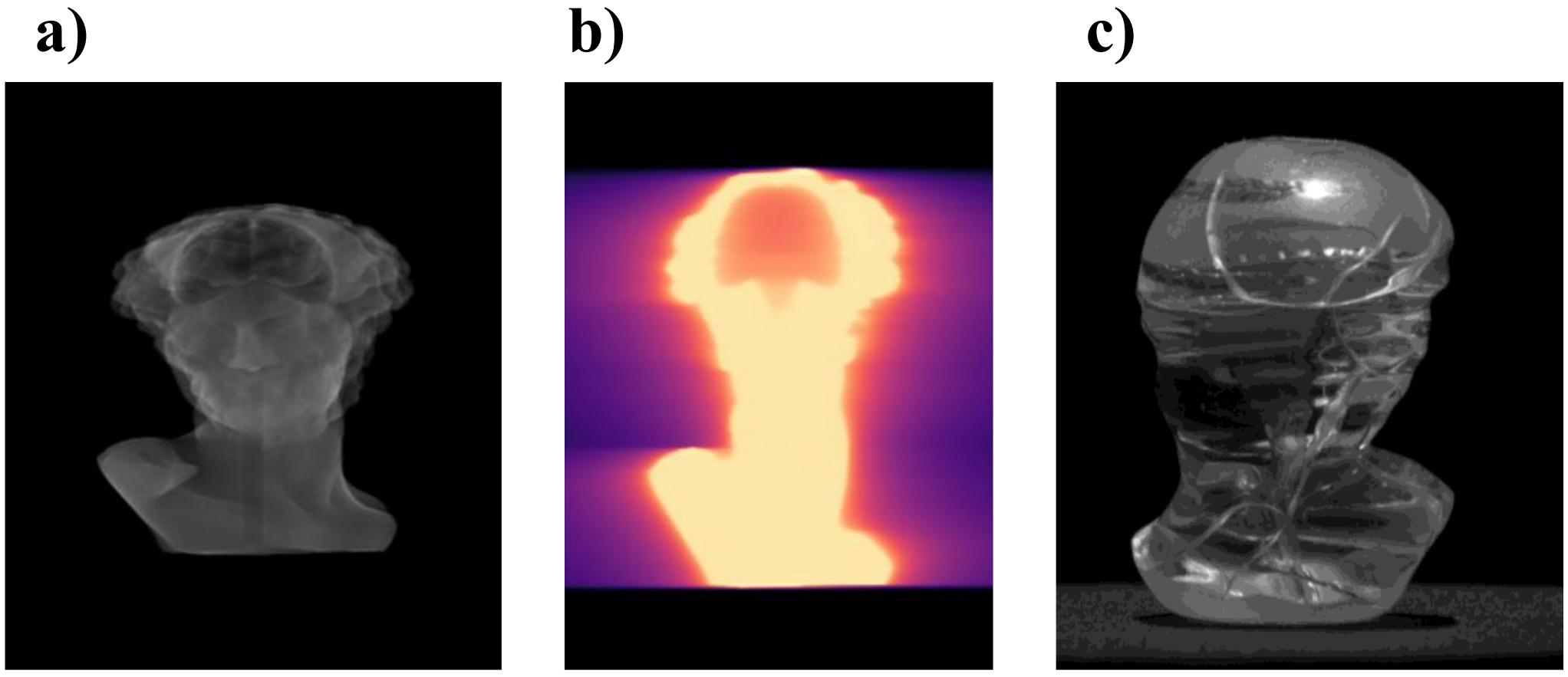

**Figure S16.** David overprint without compensation for refraction at the template: a) light pattern b) simulated dose distribution, and c) printed parts.

# Supplementary Note 17: Comparison of internal-feature fabrication approaches

**Table S13.** Comparison of approaches for forming internal features in TVAM.

| Method | Internal feature made by | Feature state during TVAM exposure | Support bath / rheology modification | Reported internal feature size | Positioning and alignment | Main constraint |
| --- | --- | --- | --- | --- | --- | --- |
| Direct TVAM [11–13] | Dose contrast in the resin | Liquid resin | No separate support bath | ≈500 µm in cm-scale acrylate parts; 150 µm reported in sintered silica with microscale optics | No insert alignment needed | Narrow exposure window; excess dose can clog channels |
| Overprinting around permanent inserts [14,15] | Retained insert; channels by dose contrast | Solid insert in gelled or liquid resin | Gelled GelMA or mechanical fixtures | 0.70–0.95 mm designed; 0.50–1.15 mm measured (Wechsler) | Printed fixtures; camera detection where used | Insert retained; stabilization and optical compensation |
| Embedded extrusion–volumetric printing (EmVP) [16,17] | Extruded second material; channels by dose contrast | Liquid or gel filament | Microgel bioresin or GelMA bath | 461 ± 26 µm volumetric negative features (2023); ≈0.5–1 mm in chips (2025) | Non-curing 520 nm projections | Bath rheology, microgel size and scattering affect fidelity |
| Sacrificial embedded extrusion [12] | Extruded non-polymerizable sacrificial ink | Liquid filament held by bath rheology | Fumed-silica-modified bath | 119 µm with a 150 µm needle; 228–248 µm measured in chips | Vial transfer preserving orientation | Geometry follows extruded filaments; ink must be flushed out |
| SOVAM (this work) | LCD-printed dissolvable template | Solid | No separate bath or added rheology modifier | 186–295 µm Schwarz lattice-channel section means (µCT); 150 µm nominal template design | Cap and notch (mechanical) | Template fabrication and dissolution; hot NaOH compatibility; void-access openings |

**Mov. S1. Helical channel.** Red liquid is injected into the helical channel of a printed cylinder (Figure 4b).

**Mov. S2. Schwarz lattice channels.** Red liquid fills the interconnected channels of the printed Schwarz lattice (Figure 3c).

**Mov. S3. Gyroid printing.** In situ shadowgraphy shows the lattice forming during TVAM printing (Figure 2d).

**Mov. S4. Retained LCD feature.** TVAM overprinting around an LCD-printed component forms the two-material assembly shown in Figure S13.

**Mov. S5. David with a brain-shaped cavity.** The David head is overprinted around a brain-shaped sacrificial template (Figure 4a).

**Mov. S6. Schwarz lattice cross-sections.** Successive µCT slices show the internal channels of the overprinted lattice (150 µm) after template dissolution (Figure 3c).